\documentclass{article}

\usepackage{arxiv}
\usepackage{natbib}
\usepackage[utf8]{inputenc} % allow utf-8 input
\usepackage[T1]{fontenc}    % use 8-bit T1 fonts
\usepackage{hyperref}       % hyperlinks
\usepackage{url}            % simple URL typesetting
\usepackage{booktabs}       % professional-quality tables
\usepackage{amsfonts}       % blackboard math symbols
\usepackage{nicefrac}       % compact symbols for 1/2, etc.
\usepackage{microtype}      % microtypography
\usepackage{lipsum}
\usepackage{graphicx}

\usepackage{graphicx} % Required for inserting images
\usepackage{amsmath}
\usepackage{mathtools}
\usepackage{algorithm}
\usepackage{amsfonts}
\usepackage{amssymb}
\usepackage{amsthm}

\usepackage[utf8]{inputenc}
\usepackage{longtable}
\usepackage{booktabs} % Para linhas horizontais de melhor qualidade
\usepackage{subcaption}
\usepackage{xcolor}

\usepackage{listings}

\usepackage{bm} % for bold math symbols like \bm{b}_i

\newtheorem{theorem}{Theorem}
\newtheorem{corollary}{Corollary}
\newtheorem{remark}{Remark}

\graphicspath{ {./images/} }

 \title{A Frailty-Based Defective Gompertz Joint Model for Longitudinal and Cure-Survival Data}

\author{
 Dionisio Alves-Neto \\
  Institute of Mathematics and Computer Sciences\\
  University of S{\~a}o Paulo\\
  S{\~a}o Carlos, Brazil \\ 
  \texttt{dionisioneto@usp.br} \\
  \And
  Vera Tomazella \\
  Department of Statistics\\
  Federal University of S{\~a}o Carlos\\
  S{\~a}o Carlos, Brazil \\
  \texttt{vera@ufscar.br} \\
  \phantom{Bordeaux Population Health, U1219}
\And
 Danilo Alvares \\
  Immunomatics, Inc.\\
  San Marcos, CA, United States \\
  \texttt{danilo@immunomatics.com} \\
  \phantom{Institute of Mathematics and Computer Sciences}
  \And
 Denis Rustand \\
  Bordeaux Population Health, U1219\\
  University of Bordeaux, INSERM\\
  Bordeaux, France\\
  \texttt{denis.rustand@u-bordeaux.fr} \\
}

\begin{document}
\maketitle
\begin{abstract}

Joint models for longitudinal and survival data have been widely used to assess the association between endogenous and exogenous factors and patient survival, particularly in cancer research. A highly plausible scenario in this context involves populations with both susceptible and non-susceptible individuals to the event of interest, revealing a cure fraction. Because joint modeling often requires a dense parameter space, specifying defective distributions for the baseline hazard is an appealing alternative, as it naturally yields a closed-form expression for the cure rate when long-term survivals are detected. In this work, we propose a joint defective model that incorporates a frailty term to account for unobserved heterogeneity, capturing the effects of both unmeasured covariates and longitudinal profiles in a survival study. Furthermore, we introduce a novel concept of risk reduction over time specifically for the defective Gompertz distribution, providing intuitive and valuable clinical insights for medical specialists. The proposed framework is formulated as a latent Gaussian model, enabling highly efficient Bayesian inference via the efficient integrated nested Laplace approximation method. We conduct simulation studies to evaluate different samples sizes and assess risk reduction at specific clinical time horizons. Finally, the proposed methodology is applied to a real-world breast cancer dataset, jointly modeling patient survival with the longitudinal biomarkers CEA and CA 15-3, which are essential for ongoing disease monitoring.
\end{abstract}


\section{Introduction}
In survival models, the failure time is a random variable that guides the development of models for analyzing clinical factors that affect the occurrence of an event of interest. The individual failure time is a censored quantity determined by $T_{i}= \text{min}(T^{*}_{i}, C_{i})$, where $T^{*}_{i}$ is the true failure time and $C_{i}$ is the censoring time (loss of follow-up of the observational unit in the experiment). Usually, survival time is defined over the sample space $\Omega = (0, \infty)$, and, in the parametric approach, we associate a probability distribution for estimating quantities of interest that describe patient survival. The choice of density satisfies following the condition $\int_{0}^{\infty} f(t) \, dt = 1$. This is the Kolmogorov’s normalization axiom, $\mathbb{P}(\Omega) = 1$. In survival analysis, this assumption implies that the event of interest will eventually occur for all observed units with probability one. However, in scenarios involving a cure fraction, this assumption may be inadequate and may introduce substantial bias into parameter estimates.

In cure or immunity scenarios, within the observed sample, there are individuals who will never experience the event of interest, either due to disease remission that has substantially improved their quality of life or due to any other factor that prevents the occurrence of the event of interest \citep{klein2014handbook}. In real-world applications, it reveals a plateau in the behavior of the survival function through descriptive tools.

Several approaches have been proposed in the literature for scenarios with cured individuals. The standard mixture model of \cite{boag1949maximum} and \cite{berkson1952survival} was the pioneering framework in this class of models, defining the survival function as $S_{p}(t) = p + (1-p) S_{0}(t)$, where $S_{0}(t)$ is a proper survival function and $p$ is the parameter responsible for capturing the cure fraction. When latent causes or latent competing risks are of interest for the occurrence of the event under study, models such as the promotion time model may be considered, with survival function $S_{p}(t) = \exp{(-\varrho \, F_{0}(t))}$, where $F_{0}(t)$ is a proper cumulative distribution function and $\varrho$ denotes the mean number of competing causes, assumed to follow a Poisson distribution \citep{yakovlev1996stochastic}. The cure fraction is given by $\exp(-\varrho)$. A more general version, which includes the model proposed by \cite{cancho2011flexible}, defines the survival function as $S_{p}(t) = (1 + \rho \varrho F_{0}(t))^{-1/\rho}$, where $F_{0}(t)$ is a proper cumulative distribution function, and $\rho$ and $\varrho$ are parameters of the negative binomial distribution associated with the competing causes. The cure fraction is computed as $(1 + \rho \varrho)^{-1/\rho}$. The model proposed by \cite{cancho2011flexible} includes both the promotion time model and the standard mixture model as particular cases.

Among the models discussed so far, we highlight some observations: ($1$) all the structures presented require a combination of a proper survival function with additional parameters (increasing the components of parameter vector); ($2$) none of them allows for proportional hazards, a property of particular interest to clinicians and specialists in the field; and ($4$) there are identifiability issues when the follow-up time is limited, especially for cured individuals who do not experience the event of interest, since the proper survival function is specified only for non-cured individuals in the listed methodologies.

Defective models constitute an interesting class within the context of censoring in clinical trials \citep{balka2009review}. A defective model is defined through an expansion of the parametric space of a proper probability distribution. After this modification, if the parameter assumes values outside the original parametric space, then

$$
\int_{0}^{\infty} f(t) , dt < 1.
$$

This behavior may appear unusual to the reader when recalling Kolmogorov’s normalization axiom, $\mathbb{P}(\Omega) = 1$. However, this axiom is still respected in the defective model. By expanding the natural parametric space, the support of the random variable is also expanded, i.e., $\Omega = (0, \infty]$. Consequently,

$$
\mathbb{P}(T\in(0,\infty]) = P(T<\infty) + P(T=\infty)
= \int_0^\infty f(t) \, dt + p = 1,
$$

where $p$ represents the proportion of the population that remains event-free indefinitely. Therefore, the defective density can be understood as a subdensity over the finite component of the sample space, while the remaining probability mass is concentrated at $\infty$, due to a cure proportion in the data.

Defective distributions have become increasingly applied in scenarios with long-term observations in clinical trials, with extensions of classical models into more flexible formulations \citep{calsavara2019defective, scudilio2019defective, rodrigues2025long,  silpa2026defective}. Defective models present four key advantages over the parametric cure models previously discussed: ($1$) defective models do not require a special structure to capture the cure fraction, this class preserves the form of the corresponding proper distribution without requiring the addition of extra parameters; ($2$) they provide an integrated mechanism for identifying cured individuals in the population, since, during the inferential process, if the parameter assumes values outside the original parameter space, this provides evidence of the presence of cured individuals beyond descriptive analysis; ($3$) Defective models allow for a proportional hazards interpretation by preserving the original structure of the corresponding proper model, an important property for clinicians; ($4$) the cure contains the same clinical covariates, random effects and other latent effects defined in the survival function.

Recent works has increased the attention to the use of biomarkers when there is a mixed population (cured and uncured individuals), the biomarkers play a key role in evaluating a time dependent random variable which offers valuable information about the evolution of indications for the individual's risk \citep{law2002joint, yu2004joint, kim2013joint, barbieri2020joint}. 

% For example, individuals diagnosed as HIV-positive, that is, infected with the human immunodeficiency virus (HIV), are commonly monitored through CD4 cell counts, which serve as an indicator of immune system status. CD4 cells are lymphocytes that circulate in the bloodstream and play a central role in defending the body against infections caused by foreign microorganisms, such as viruses and bacteria. In healthy individuals, CD4 cell counts typically range from approximately 500 to 1,500 cells/mm³ of blood, whereas levels below 200 cells/mm³ constitute a warning sign for an increased risk of opportunistic diseases and other comorbidities. Therefore, patients living with HIV, particularly those in advanced stages of infection, require continuous monitoring of this biomarker over time in order to prevent progression to AIDS, a condition associated with increased morbidity and mortality. Nevertheless, high levels of CD4 counts can indicate a long-term survival and ever cancer-free status in the future \cite{hoffman1999significance}.
 
The defective modeling framework for mixed populations was explored in the context of joint models by specifying a defective Gompertz distribution for the survival submodel, with application to data involving individuals with epilepsy who may be potentially immune to seizure recurrence \citep{alvesneto2025new}. This study extends the model proposed by \cite{alvesneto2025new} by introducing a frailty term into the survival submodel. This latent variable accounts for unobserved heterogeneity among individuals from unmeasured covariates, whether endogenous or exogenous. Failing to account for this individuals' frailty can yield biased estimates, inflate uncertainty, and attenuate the regression coefficients. This extension for defective modeling is explored by \cite{scudilio2019defective} and \cite{hajizadeh2023defective}, but not yet in the field joint modeling.

In addition to this main objective, this study makes the following contributions: ($1$) a new interpretation of cure in terms of time-varying effects, random effects associated with longitudinal biomarkers, and the frailty term; ($2$) the formulation of the proposed model as a Latent Gaussian Model (LGM), enabling efficient Bayesian estimation via the integrated nested Laplace approximation (INLA); ($3$) the introduction of a new theorem within the cure-fraction framework for the defective Gompertz distribution; and ($4$) a novel interpretation of the individual survival function in terms of cure and risk decrease.

\begin{figure}[h]
    \centering
    \includegraphics[width=0.5\linewidth]{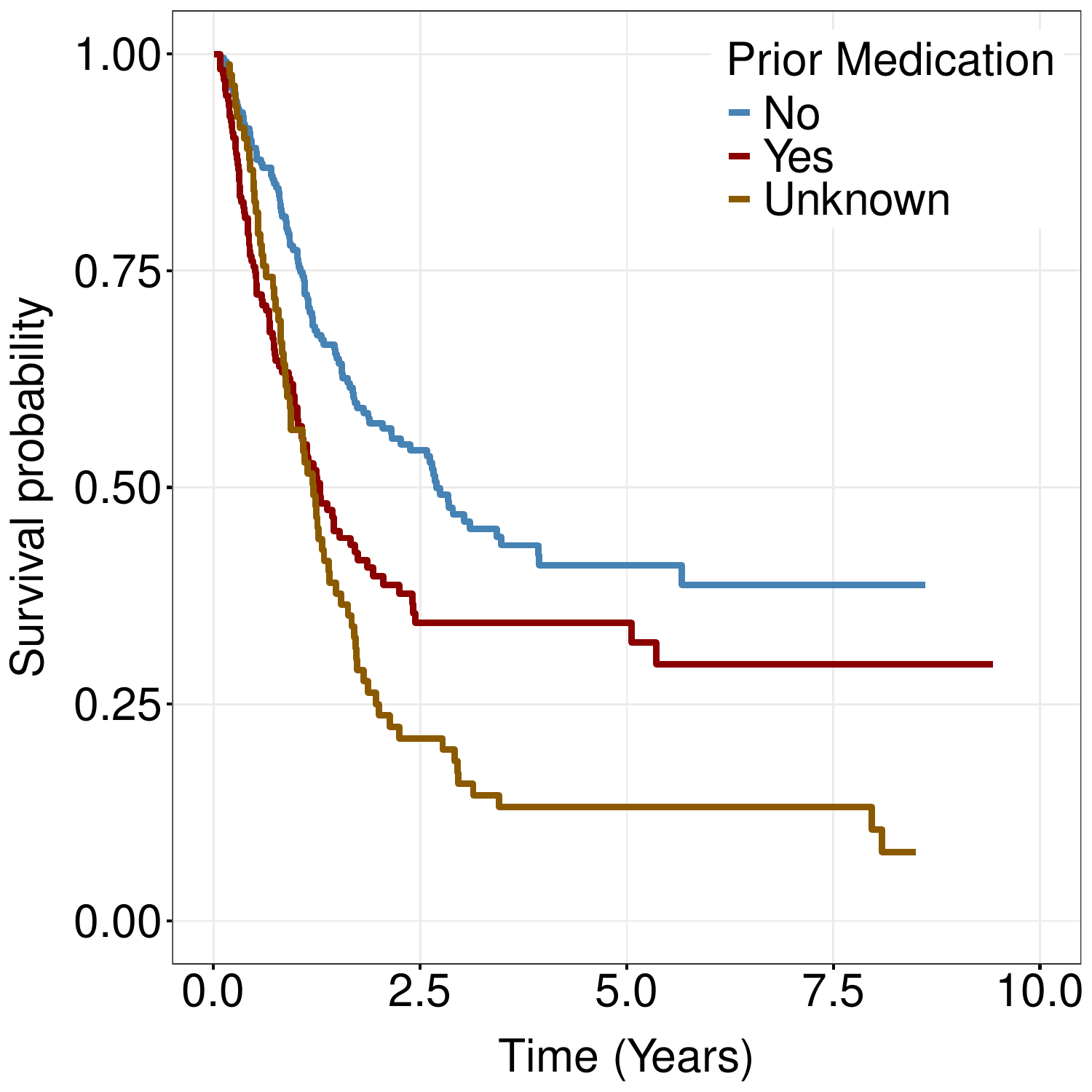}
    \caption{Non-parametric survival curves for TNBC patients according to prior medication status (No, Yes or Unknown).}
    \label{fig:survival_curve_breast_cancer}
\end{figure}

The development of this study was motivated by the MSK-CHORD dataset \citep{MSK-CHORD2024}. This dataset is recent and has been reported in clinical contexts \citep{tran2025ai, bandlamudi2026cancer, reardon2026convergence}. However, to the best of our knowledge, no joint modeling framework has yet been developed using the information made available in this large dataset containing more than 24,950 patients. Among the several cancer types collected in the study, the nonparametric description of the survival curve for patients with triple-negative breast cancer (TNBC) reveals a characteristic plateau, whose shape suggests the presence of a potential cured fraction in the data (Figure \ref{fig:survival_curve_breast_cancer}) for patients who received or not prior medications or treatments before the experiment. In addition, the dataset includes relevant clinical covariates and longitudinal measurements of two biomarkers associated with disease progression: CEA (carcinoembryonic antigen) and CA 15-3 (cancer antigen 15-3). The latter is more closely associated with breast cancer, as it is a protein produced predominantly by breast cancer cells and released into the bloodstream.

In this first section, we provided the introduction and goals of this work. The remaining paper is organized as follows: 

Section \ref{sec2:methods} discusses the proposed model, a new theorem for the defective Gompertz distribution, and the INLA estimation process. Section \ref{sec:simulation} presents a simulation study for different samples sizes highlighting the role of frailty and concepts introduced in Section \ref{sec2:methods}. Section \ref{sec:application} applies the proposed model to real-world breast cancer data, unexplored in the medical literature, utilizing the biomarkers $\log(\text{CEA})$ and $\log(\text{CA 15-3})$. Section \ref{sec:conclusions} concludes with final remarks and future research directions.

\section{Methods}
\label{sec2:methods}

\subsection{The defective Gompertz distribution}

The Gompertz distribution considers the lifetime $T$ conditioned to parameters $\alpha$ and $\mu$, has the density, survival and hazard functions, respectively, given by

\begin{equation}
    f(t; \alpha, \mu)= \mu \exp(\alpha t) \, \exp\left(-\dfrac{\mu}{\alpha} \left[\exp(\alpha t) - 1\right] \right),
\end{equation}

\begin{equation}
    S(t; \alpha, \mu) = \exp\left(-\dfrac{\mu}{\alpha} \left[\exp(\alpha t) - 1\right] \right),
\end{equation}

\begin{equation}
    h(t; \alpha, \mu) =\mu \exp(\alpha t),
\end{equation}

\noindent where $\alpha>0$, $\mu >0$ and $t >0$. The Gompertz distribution belongs is one the most famous approaches in the class of defective distributions. It means that expanding the parameter space of $\alpha$ to negative values, i.e, $\alpha \in \mathbb{R}$, offers the improper behavior of all functions presented above. For long-term survival data, once $\alpha<0$, the cure proportion can be easily computed as

\begin{align}
    \lim_{t \rightarrow \infty} S(t; \alpha, \mu) = \lim_{t \rightarrow \infty} \exp\left(-\dfrac{\mu}{\alpha} \left[\exp(\alpha t) - 1\right] \right) = \exp\left(-\dfrac{\mu}{\alpha} \left[ \lim_{t \rightarrow \infty} \exp(\alpha t) - 1\right] \right) = \exp \left(\dfrac{\mu}{\alpha}\right) = p \in (0,1).
    \label{eq:cure_fraction_baselineGompertz}
\end{align}

\subsection{The joint model for longitudinal and cure-survival data under frailty }

Let $Y_{ijk}$ denote the longitudinal outcome for individual $i$ ($i = 1, \dots, n$) at observation time $t_{ijk}$, where $j = 1, \dots, n_{ik}$ indexes the measurement occasion and $k = 1, \dots, K$ indexes the biomarker. We assume that the repeated continuous measurements $Y_{ijk}$ follow a Gaussian distribution where the conditional mean (true longitudinal trajectory), $\eta^{L}_{ijk}$, is modeled in terms of fixed and random effects in the following longitudinal submodel 

\begin{align}
    \label{eq:longitudinal_submodel}
    Y_{ijk} &\sim \mathcal{N}(\eta^{L}_{ijk}, \sigma_{\varepsilon_{k}}^{2}) \nonumber\\ 
    \eta^{L}_{ijk} &= x_{ijk}^\top \beta_k + z_{ijk}^\top b_{ik} \\
    & \bm{b}_{i} \sim \mathcal{N}(\bm{0}, \bm{\Sigma}). \nonumber
\end{align}

where $x_{ijk}$ and $z_{ijk}$ are covariate vectors for fixed and random effects, respectively; $\beta_k$ is a vector of effects quantifying the fixed effects to the $k-$th biomarker; and $\bm{b}_{i} = {b_{ik}; k = 1, \dots, K}$ is the vector of individual random effects from the $i-$th with a multivariate normal distribution with mean zero and variance-covariance matrix $\Sigma$.

For the survival submodel, the individual hazard function represents the instantaneous risk of experiencing the event. Accounting for time-invariant covariates ($\boldsymbol{w}_{i}$), an additive individual frailty term ($v_i$), and individual-level deviations in the observed biomarkers ($\boldsymbol{b}_i$), the hazard is defined as

\begin{align}
    \label{eq:individual_risk}
    h_{i}(t \mid \bm{w}_i, \bm{b}_{i}, v_i) &= \lim_{\Delta t \to 0} \frac{P(t \le T < t + \Delta t \mid T \ge t,  \boldsymbol{w}_i, \boldsymbol{b}_i, v_i)}{\Delta t} \nonumber \\
    &=  \exp(v_i) \, \exp(\alpha t + \gamma_{0}) \exp\left( \boldsymbol{w}^\top_{i} \boldsymbol{\psi} + \sum_{k=1}^{K} \boldsymbol{b}_{ik}^\top \boldsymbol{\gamma}_{k}   \right) \nonumber \\
     &=  \exp\left( \alpha t + \gamma_{0} + v_i + \boldsymbol{w}^\top_{i} \boldsymbol{\psi} + \sum_{k=1}^{K} \boldsymbol{b}_{ik}^\top \boldsymbol{\gamma}_{k}   \right).
\end{align}

\noindent where $\alpha \in \mathbb{R}$ is the shape parameter of the defective Gompertz distribution; $\gamma_{0} \in \mathbb{R} $ is the parameter of the baseline risk at the beginning of the study, considering the reparameterization $\mu = \exp(\gamma_{0})$; and $\boldsymbol{\psi}$ is the vector of regression coefficients associated with the time-invariant covariates $\boldsymbol{w}_i$ (such as biological sex, genetics, or baseline treatment group). Furthermore, $\boldsymbol{\gamma}_k \in \mathbb{R}$ is the vector of association parameters for the $k$-th biomarker. These coefficients measure the strength and direction of the relationship between the true trajectory deviations of the biomarker ($\boldsymbol{b}_{ik}$) and the individual's risk of experiencing the event. For instance, if a component of $\boldsymbol{\gamma}_k$ is positive, higher values in that biomarker's trajectory indicate a higher risk of failure. $v_{i} \in \mathbb{R}$ represents the reparameterized multiplicative individual frailty, acting additively on the log-hazard scale. To guarantee the identifiability of the model parameters, specifically preventing confounding between the baseline hazard intercept ($\gamma_0$) and the frailty effect, we assume that $v_i$ follows a normal distribution centered at zero, $v_i \sim \mathcal{N}(0, \varpi^2)$. Under this constraint, $\mathbb{E}(v_i) = 0$, ensuring that the baseline hazard functions as the reference risk for a median individual ($v_i = 0$) with baseline covariates.

While the random effects associated with the biomarkers capture differences in longitudinal profiles, this work also incorporates a random effect into the individual frailty term $v_{i}$ to capture distinct survival behaviors, even among individuals with identical covariates and identical longitudinal trajectories. Furthermore, within the cure fraction framework, we can also obtain an asymptotic evaluation of the survival (and even long-term behavior) probability in scenarios where uncollected covariates are omitted.

The equation presented in \eqref{eq:longitudinal_submodel} is an extension of the model introduced by \cite{alvesneto2025new}, which now allows for the study of the impact of unobserved covariates on individual risk. In addition to the hazard function, it is also of interest to investigate the individual behavior of the survival function, considering the baseline hazard function under the defective Gompertz distribution. To this end, the cumulative hazard function is given by

\begin{align}
    H_{i}(t \mid \bm{w}_i, \bm{b}_{i}, v_i) &= \int_{0}^{t} \exp\left(\alpha u + \gamma_{0} + v_i + \boldsymbol{w}^\top_{i} \boldsymbol{\psi} + \sum_{k=1}^{K} \boldsymbol{b}_{ik}^\top \boldsymbol{\gamma}_{k}   \right) \, du \nonumber\\
    &=  \exp\left(\gamma_{0} + v_i +  \boldsymbol{w}^\top_{i} \boldsymbol{\psi} + \sum_{k=1}^{K} \boldsymbol{b}_{ik}^\top \boldsymbol{\gamma}_{k}   \right) \int_{0}^{t} \exp(\alpha u ) \, du \nonumber\\
    &=  \exp\left(\gamma_{0} + v_i +  \boldsymbol{w}^\top_{i} \boldsymbol{\psi} + \sum_{k=1}^{K} \boldsymbol{b}_{ik}^\top \boldsymbol{\gamma}_{k}   \right) \frac{1}{\alpha} \left[\exp(\alpha t) - 1\right].
    \label{eq:cumulated_hazard}
\end{align}
    
Based on Equation \eqref{eq:cumulated_hazard}, we can derive the survival function in a closed-form to study its possible defective behavior when there is a population of cured individuals.

\begin{align}
    \label{eq:survival_function_survsubmodel}
    S_{i}(t \mid \bm{w}_i, \bm{b}_{i}, v_i) = \exp \left\{- H_{i}(t \mid \bm{w}_i, \bm{b}_{i}, v_i)\right\} =  \exp \left\{\frac{1}{\alpha} \left[1-\exp(\alpha t)\right] \exp\left( \gamma_{0} + v_i  + \boldsymbol{w}^\top_{i} \boldsymbol{\psi} + \sum_{k=1}^{K} \boldsymbol{b}_{ik}^\top \boldsymbol{\gamma}_{k}  \right) \right\}.
\end{align}

Based on the survival function given in Equation \eqref{eq:survival_function_survsubmodel}, it is possible to verify the conditions for the defective behavior as happens in the baseline defective Gompertz distribution.

\begin{theorem}
\label{teo1:st_defective}
 If $S_{0}(t)$ is defective, then $S_{i}(t)$ is also defective.
\end{theorem}

\begin{proof}
Suppose $\alpha < 0$. Then

\begin{align}
    \lim_{t \rightarrow \infty} S_{i}(t \mid \bm{w}_i, \bm{b}_{i}, v_i) &= \lim_{t \rightarrow \infty} \exp \left\{ \frac{1}{\alpha} \left[1-\exp(\alpha t)\right] \exp\left( \gamma_{0} + v_i  + \boldsymbol{w}^\top_{i} \boldsymbol{\psi} + \sum_{k=1}^{K} \boldsymbol{b}_{ik}^\top \boldsymbol{\gamma}_{k}  \right) \right\} \nonumber \\
    &= \exp \left\{ \frac{1}{\alpha}\left[1-\lim_{t \rightarrow \infty} \exp(\alpha t)\right] \exp\left( \gamma_{0} + v_i  + \boldsymbol{w}^\top_{i} \boldsymbol{\psi} + \sum_{k=1}^{K} \boldsymbol{b}_{ik}^\top \boldsymbol{\gamma}_{k}  \right) \right\} \nonumber \\
    &= \exp \left\{ \frac{1}{\alpha} \exp\left( \gamma_{0} + v_i  + \boldsymbol{w}^\top_{i} \boldsymbol{\psi} + \sum_{k=1}^{K} \boldsymbol{b}_{ik}^\top \boldsymbol{\gamma}_{k}  \right) \right\} = p_{i}
    \label{eq:individual_cure_fraction}
\end{align}

Since $\exp\left( \gamma_{0} + v_i  + \boldsymbol{w}^\top_{i} \boldsymbol{\psi} + \sum_{k=1}^{K} \boldsymbol{b}_{ik}^\top \boldsymbol{\gamma}_{k}  \right) > 0$, Equation \eqref{eq:individual_cure_fraction} inherently produces a value ($p_i$) within the $(0, 1)$ interval, denoting the individual cure fraction evaluated alongside frailty, random effects, and time-invariant covariates. In comparison to Equation \eqref{eq:cure_fraction_baselineGompertz} and the reparametrization of the scale parameter ($\mu=\exp(\gamma_{0}), \gamma_{0} \in \mathbb{R}$), we can interpret the result in Equation \eqref{eq:individual_cure_fraction} as the impact on the baseline scale parameter, where $\gamma_{0}$ is a global intercept. Consequently, positive covariate effects, frailties or positive longitudinal associations indicate a higher susceptibility to the event, inherently yielding a lower subject-specific cure rate.

The individual hazard function, as expressed in Equation \eqref{eq:individual_risk}, provides insight into how an individual's risk evolves over time under the influence of frailty, baseline covariates, and random effects from biomarkers. For any given individual in a clinical sample that includes long-term survivors, it is straightforward to verify that $h_{i}(t \mid \bm{w}_i, \bm{b}_{i}, v_i)$ is continuous for all $t>0$, since $h_{i}(t \mid \bm{w}_i, \bm{b}_{i}, v_i) \propto \exp(\alpha t)$. Our next step is to determine whether the behavior of the hazard function is constant, monotonically increasing, monotonically decreasing, or non-monotonic (e.g., a bathtub curve) in the presence of a cure fraction. Since $\alpha < 0$, the first derivative of the hazard function with respect to time is strictly negative as follows

\begin{align}
    \label{eq:non_increasing_risk}
    \frac{d \, h_{i}(t \mid \bm{w}_i, \bm{b}_{i}, v_i)}{d \, t} = \exp\left( \gamma_{0} +  v_{i}  + \boldsymbol{w}^\top_{i} \boldsymbol{\psi} + \sum_{k=1}^{K} \boldsymbol{b}_{ik}^\top \boldsymbol{\gamma}_{k} \right)  \exp(\alpha t ) \, \alpha < 0.
\end{align} 

Therefore, the baseline Gompertz specification with $\alpha < 0$ implies a monotonically decreasing individual risk over time. 

As we investigated the behavior of $S_{i}(t \mid \boldsymbol{w}_i, \boldsymbol{b}_{i}, v_i)$ as time goes to infinity (Theorem \ref{teo1:st_defective}) when cure fraction is detected, it is important to investigate also how the dynamics of individual risk is after the follow-up period (when $t \rightarrow \infty$) when $\alpha <0$, that is, 

\begin{align}
    \label{eq:dissipated_risk}
    \lim_{t \rightarrow \infty} h_{i}(t \mid \bm{w}_i, \bm{b}_{i}, v_i) &= \lim_{t \rightarrow \infty} \exp\left( \gamma_{0} +  v_{i}  + \boldsymbol{w}^\top_{i} \boldsymbol{\psi} + \sum_{k=1}^{K} \boldsymbol{b}_{ik}^\top \boldsymbol{\gamma}_{k} \right)  \exp(\alpha t ) \nonumber \\
    &= \exp( \lim_{t \rightarrow \infty}  \alpha t) \exp\left( \gamma_{0} +  v_{i}  + \boldsymbol{w}^\top_{i} \boldsymbol{\psi} + \sum_{k=1}^{K} \boldsymbol{b}_{ik}^\top \boldsymbol{\gamma}_{k} \right) = 0
\end{align}

Since $\exp( \lim_{t \rightarrow \infty}  \alpha t) =0 \Longrightarrow \lim_{t \rightarrow \infty} h_{i}(t \mid \boldsymbol{w}_i, \boldsymbol{b}_{i}, v_i) =0$. 

This can be clinically interpreted as: when there is a cure fraction in the population (identified via the parameter $\alpha$), the individual risk will be, at some point, be dissipated. It means at some point after the follow-up the individual risk will be vanished and may indicate possible remission of cancer or other disease. This conclusion can be extended for the entire population considering $h_{i}(t \mid \bm{w}_i, \bm{b}_{i}, v_i) \propto \exp(\alpha t)$, that is, discarding the effects of frailty, covariates and individual-level random effects. Based on Equations \eqref{eq:non_increasing_risk} and \eqref{eq:dissipated_risk}, we are motivated to propose the following theorem.

\begin{theorem}[Existence, uniqueness, and invariance]
\label{teo2:comparison_initial_risk}
Supose $\alpha < 0$, let $r \in (0, 1)$ be an arbitrary risk remaining fraction, it means (1-r) represents an risk reduction. The following properties hold for the individual risk:

\begin{itemize}
    \item[\textbf{I.}] \textbf{Existence and uniqueness:} There exists a unique global time $t_r > 0$ such that the hazard at time $t_r$ is exactly equal to the fraction $r$ of the initial hazard:
    \begin{equation}
        h_i(t_r \mid \bm{w}_i, \bm{b}_{i}, v_i) = r \, h_i(0 \mid  \bm{w}_i, \bm{b}_{i}, v_i).
    \end{equation}

    \item[\textbf{II.}] \textbf{Invariance to covariates, random effects and frailty:} The global time $t_r$ is global for all individuals in the population. Furthermore, it is strictly independent of the random effects vector $\bm{b}_i$, the frailty term $v_i$, and clinical covariates information $\bm{w}_{i}$.
\end{itemize}
\end{theorem}

\begin{proof}
First, we evaluate the hazard function (Equation \eqref{eq:individual_risk}) at time zero ($t=0$) for a given patient:
\begin{equation}
\label{eq:risk_initial_experiment}
    h_i(0 \mid  \bm{w}_i, \bm{b}_{i}, v_i) = \exp\left( \gamma_{0} +  v_{i} + \bm{w}^\top_{i} \bm{\psi} + \sum_{k=1}^{K} \bm{b}_{ik}^\top \bm{\gamma}_{k} \right).
\end{equation}

The time corresponding (global time) for remaining risk $r$, $t_r$, is given by
\begin{equation}
    \label{eq:comparing_risks}
    h_i(t_r \mid  \bm{w}_i, \bm{b}_{i}, v_i) = r \, h_i(0 \mid  \bm{w}_i, \bm{b}_{i}, v_i).
\end{equation}

Substituting the proportional hazards formulations into both sides of Equation \eqref{eq:comparing_risks}, we obtain
\begin{equation}
     \exp\left( \gamma_{0} +  v_{i}  + \alpha t_r+ \bm{w}^\top_{i} \bm{\psi} + \sum_{k=1}^{K} \bm{b}_{ik}^\top \bm{\gamma}_{k} \right) = r \exp\left( \gamma_{0} +  v_{i} + \bm{w}^\top_{i} \bm{\psi} + \sum_{k=1}^{K} \bm{b}_{ik}^\top \bm{\gamma}_{k} \right).
\end{equation}

Eliminating the common frailty, intercept, covariate, and random-effect terms from both sides reduces the equation to

\begin{equation}
    \exp(\alpha t_r) = r,
    \label{eq:global_time_and_risk_remaining22}
\end{equation}

and applying the natural logarithm to both sides yields the analytical solution for $t_r$:

\begin{equation}
    t_r = \frac{\log(r)}{\alpha}
    \label{eq:global_time_and_risk_remaining}
\end{equation}

Since $r \in (0, 1)$, it follows that $\log(r) < 0$. Given our assumption that $\alpha < 0$, the resulting time $t_r$ is strictly positive and uniquely determined solely by $r$ and $\alpha$.
\end{proof}

Theorem \ref{teo2:comparison_initial_risk} establishes a new foundation for defective modeling based in the defective Gompertz distribution. It offers for specialists a new interpretation of health for clinical samples with immune individuals in terms of the initial risk as the starting point. The practical applications is the investigation of the risk reduction in term of a percentage, given by $(1-r)\%$, also connected uniquely with a time $t_r$, called as the global time for risk reduction, i.e, to evaluate the survival when time the entire population will reduce the $(1-r)\%$ of the initial risk. For example, if we are interested in studying a 60\% risk remaining in terms of the beginning of the experiment, the risk reduction for a given patient is 40\% and can be studied individually trough $ h_i(t_r \mid \bm{w}_i, \bm{b}_{i}, v_i) = 0.60 \, h_{i}(0 \mid \bm{w}_i, \bm{b}_{i}, v_i)$. This represent for clinicians a practical analysis for risk reduction beyond studying the only survival over time. 

In addition to individual risk, it is interesting to evaluate patient survival in light of this novel interpretation of initial risk reduction and its associated time. Furthermore, we wish to explore this concept of initial risk reduction and individual cure, presented in closed form in Theorem \ref{teo1:st_defective}. For this reason, we provide the following corollary.

\begin{corollary}
\label{cor1:survival_cure_risk_reduction}
Let $t_r = \log(r)/\alpha$ denote the time at which the initial risk of the $i$-th individual is reduced to a proportion $r \in (0, 1)$ of its baseline value, assuming $\alpha < 0$. Under the defective survival model with clinical covariates $\bm{w}_i$,  random effects $\bm{b}_i$, and individual frailty $v_i$, the survival function evaluated at time $t_r$ is strictly determined by the individual cure fraction $p_i$ and the risk reduction proportion $(1-r)$, such that:
\begin{equation}
    S_{i}(t_r \mid \bm{w}_i, \bm{b}_{i}, v_i) = p_{i}^{(1-r)}.
\end{equation}
\end{corollary}

\begin{proof}

Evaluating the cumulative hazard (Equation \eqref{eq:cumulated_hazard}) at time $t_r = \log(r)/\alpha$, the term $\exp(\alpha t_r)$ simplifies to $r$. Thus, the explicit form of the cumulative hazard at $t_r$ becomes
\begin{equation}
    \label{eq:Cum_hazard_tc}
    H_{i}(t_r \mid \bm{w}_i, \bm{b}_{i}, v_i) =\exp\left( \gamma_{0} + v_i  + \boldsymbol{w}^\top_{i} \boldsymbol{\psi} + \sum_{k=1}^{K} \boldsymbol{b}_{ik}^\top \boldsymbol{\gamma}_{k}   \right) \frac{1}{\alpha} \left[r - 1\right].
\end{equation}

Remember in Equation \eqref{eq:risk_initial_experiment}, at the beginning of the follow-up ($t=0$), the initial risk for the $i$-th individual is expressed as
\begin{equation*}
    h_i(0 \mid \bm{w}_i, \bm{b}_{i}, v_i) = \exp\left(\gamma_{0} + v_{i} + \bm{w}^\top_{i} \bm{\psi} + \sum_{k=1}^{K} \bm{b}_{ik}^\top \bm{\gamma}_{k} \right).
\end{equation*}

Substituting $h_i(0 \mid \bm{w}_{i}, \bm{b}_i, v_i)$ into the cumulative hazard function presented in Equation \eqref{eq:Cum_hazard_tc} yields
\begin{equation}
    H_{i}(t_r \mid \bm{w}_i, \bm{b}_{i}, v_i) = \frac{r - 1}{\alpha} h_i(0 \mid \bm{w}_{i}, \bm{b}_i, v_i).
\end{equation}
Consequently, the survival function at time $t_r$, given by $S_i(t_r \mid \bm{w}_i, \bm{b}_{i}, v_i) = \exp\{-H_i(t_r \mid \bm{w}_i, \bm{b}_{i}, v_i)\}$, is 
\begin{equation}
    \label{eq:survival_funtion_tc}
    S_i(t_r \mid \bm{w}_{i}, \bm{b}_i, v_i) = \exp \left\{ \dfrac{1 - r}{\alpha} h_i(0 \mid \bm{w}_{i}, \bm{b}_i, v_i) \right\}.
\end{equation}
From previous results (Theorem \ref{teo1:st_defective}), the individual cure fraction can be expressed as 

$$p_{i} = \exp \left\{ \frac{1}{\alpha} \exp\left( \gamma_{0} + v_i  + \boldsymbol{w}^\top_{i} \boldsymbol{\psi} + \sum_{k=1}^{K} \boldsymbol{b}_{ik}^\top \boldsymbol{\gamma}_{k}  \right) \right\}  =  \exp \left\{ \frac{1}{\alpha} h_i(0 \mid \bm{w}_{i}, \bm{b}_i, v_i) \right\}.$$ 

Therefore, we can rewrite the survival function at $t_r$ (Equation \eqref{eq:survival_funtion_tc}) as:
\begin{equation}
    S_i(t_r \mid \bm{w}_{i}, \bm{b}_i, v_i) = \left[ \exp \left\{ \dfrac{1}{\alpha} h_i(0 \mid \bm{w}_{i}, \bm{b}_i, v_i) \right\} \right]^{(1-r)} = p_{i}^{(1-r)}.
    \label{eq:surv_cure_relationship}
\end{equation}
This concludes the proof.
\end{proof}

\begin{remark}[Asymptotic and boundary behaviors]
\label{remark1_col1}
The derived relationship in Equation \eqref{eq:surv_cure_relationship} exhibits consistent behavior with traditional clinical interpretation at the limits of the follow-up period:
\begin{itemize}
    \item \textbf{At baseline ($r \to 1, (1-r) \to 0$):} This implies a $0\%$ reduction in the initial risk ($t_r = 0$). The survival function evaluates to $S_i(0 \mid \bm{w}_{i}, \bm{b}_i, v_i) = p_{i}^{1-1} = 1$, representing the maximum survival state during the follow-up over the defective survival submodel.
    \item \textbf{In the long term ($r \to 0, (1-r) \to 1$):} As the initial risk is fully diminished ($t_r \to \infty$), the survival function converges to the ultimate stage of survival, the probability of cure, i.e, $\lim_{r \to 0} S_i(t_r \mid \bm{w}_{i}, \bm{b}_i, v_i) = p_{i}^{1-0} = p_{i}$.
\end{itemize}
\end{remark}

\begin{remark}[Clinical interpretation]
\label{remark2_col1}
The equation $S_i(t_r \mid \bm{w}_{i}, \bm{b}_i, v_i) = p_{i}^{(1-r)}$ provides a powerful medical intuition. It demonstrates that the probability of a patient surviving beyond $t_r$ is always strictly greater than their long-term cure fraction ($p_i$), dynamically adjusting upward based on the reduction proportion of initial risk ($1-r$). Since $p_{i} \in (0,1)$, the current survival probability is strictly greater than the long-term cure fraction.
\end{remark}

We highlight the important contributions of \ref{remark1_col1} and \ref{remark2_col1} of Corollary \ref{cor1:survival_cure_risk_reduction} for the reader through the following example.

Suppose $\alpha = -0.1$, i.e, the model identifies cure in the observed sample (negative value for $\alpha$). If clinician wants to evaluate a $10\%$ reduction in the initial risk ($1-r = 0.1 \implies r = 0.9$). The global time computed is $t_{0.9} = \frac{\log(0.9)}{-0.1} \approx 1$ year. For a patient with a cure probability $p_i = 0.20$ under the influence of covariates, frailty and random effects, their survival at a $10\%$ risk reduction is, approximately, 
\begin{equation*}
    S_i(t_r \mid \bm{w}_{i}, \bm{b}_i, v_i) = 0.20^{0.10} \approx 0.851.
\end{equation*}

One can be interested in evaluate more levels of risk reduction and remaining risk over the fixed probability of cure provided by the defective joint model. Table \ref{tab:scenarios_ex1} gives the value of survival probability for a fixed cure (under the influence of covariates, individual-level random effects and frailty) over the retained risk ($r$) and risk reduction ($1-r$).

\begin{table}[h]
    \centering
    \caption{Behavior of the survival function $S_i(t_r \mid \bm{w}_{i}, \bm{b}_i, v_i) = p_{i}^{(1-r)}$ for a given patient with a cure fraction of $p_i = 0.20$ over initial risk reduction.}
    \label{tab:survival_example}
    \begin{tabular}{@{}cccc@{}}
        \toprule
        \textbf{$r$} & \textbf{($1-r$)} & \textbf{$p_{i}^{(1-r)}$} & \textbf{$S_i(t_r)$} \\ \midrule
        1.00 (Baseline) & 0.00 & $0.20^{0.00}$ & 1.000 (100\%) \\
        0.90 & 0.10 & $0.20^{0.10}$ & 0.851 (85.1\%) \\
        0.75 & 0.25 & $0.20^{0.25}$ & 0.668 (66.8\%) \\
        0.50 (Half reduction) & 0.50 & $0.20^{0.50}$ & 0.447 (44.7\%) \\
        0.25 & 0.75 & $0.20^{0.75}$ & 0.299 (29.9\%) \\
        0.10 & 0.90 & $0.20^{0.90}$ & 0.235 (23.5\%) \\
        0.00 (Long-term) & 1.00 & $0.20^{1.00}$ & 0.200 (20.0\%) \\ \bottomrule
    \end{tabular}
    \label{tab:scenarios_ex1}
\end{table}

\subsection{Bayesian inference}

Hierarchical Bayesian models are a natural approach for the joint modeling of longitudinal and survival data. Due to the sharing of information between both processes, Bayesian estimation is convenient, as uncertainty is propagated via the joint posterior distribution and observational studies naturally contain multiple hierarchical levels. Under the Bayesian paradigm, researchers can specify their uncertainty about the experiment through a probability distribution called the prior, $\pi(\bm{\theta})$, whereas the experiment provides the likelihood, which conditions the data on the parameters of interest, $\pi(\bm{D} \mid \bm{\theta})$. In our joint model, the vector of parameters associated with subject $i$ is given by $\bm{\theta}_{i} = (\bm{b}_{i}, v_{i}, \bm{\vartheta})$, where $\bm{b}_{i} = (b_{i1}, \dots, b_{iK})$ is the vector of individual random effects, $v_{i}$ represents the individual frailty, and $\bm{\vartheta} = (\bm{\beta}, \bm{\Sigma}, \varpi, \alpha, \gamma_{0}, \bm{\gamma}_{1}, \dots, \bm{\gamma}_{K})$ denotes the vector of population-level parameters (comprising fixed effects, variance/covariance components, and association/survival parameters). In the context of clinical studies, the individual dataset $D_{i} = \{T_{i}, \delta_{i}, Y_{ijk}; j = 1, \dots, n_{i}; k = 1, \dots, K\}$ contains the observed variables for subjects $i = 1, \dots, n$. Consequently, the full vector of parameters is $\bm{\theta} = \{\bm{\theta}_{i}; i = 1, \dots, n\}$, and the complete dataset is $\bm{D} = \{D_{i}; i = 1, \dots, n\}$. The prior distribution and the likelihood are combined via Bayes' theorem.

$$
\pi(\bm{\theta} \mid \bm{D}) = \dfrac{\pi(\bm{D} \mid \bm{\theta}) \, \pi( \bm{\theta})}{\pi(\bm{D})} \varpropto \pi(\bm{D} \mid \bm{\theta}) \pi( \bm{\theta}).
$$

The quantity $\pi(\bm{D})$, the distribution of the data unconditioned on the parameters (also known as the normalizing constant), is analytically intractable in most cases. It is given by the integral

$$\pi(\bm{D}) = \int \pi(\bm{D} \mid \bm{\theta}) \pi(\bm{\theta}) \, d\bm{\theta}.$$

Even if the likelihood and prior distributions have closed forms, multidimensional models rarely admit closed-form solutions for the integral above. An alternative is to use Markov chain Monte Carlo (MCMC) methods. The goal of MCMC methods is to generate samples $\{\bm{\theta}^{(s)}; s = 1, \dots, S\}$ from a target distribution ($\pi(\bm{\theta} \mid \bm{D})$) by constructing a Markov chain whose stationary distribution is the posterior. Using these MCMC samples, point and interval estimates for the parameters of interest are obtained. However, diagnostic analysis of the MCMC samples is required to assess autocorrelation and the burn-in period of the chains. Furthermore, depending on the model's complexity, specifically in terms of dimensionality and the number of observations, the computational time required to obtain a sufficient number of post-convergence samples can be easily large, thereby increasing computational costs. Recently, numerous studies have adopted the integrated nested Laplace approximation (INLA) methodology as a more efficient alternative for Bayesian estimation. The next section presents  this methodology in more details.

The full likelihood function is derived in terms of the advantage of conditional independence between the biomarker
$Y_{ijk}$ and the tuple $(T^{*}_{i}, \delta_{i})$

% \begin{equation}
% \pi(D_i \mid \bm{\theta}_i) =  \int_{\bm{b}_i} \int_{{v}_i} \left[ \pi(T_i, \delta_i \mid \bm{\theta}_i) \prod_{k=1}^K \prod_{j=1}^{n_{ik}} \pi(Y_{ijk} \mid \bm{\theta}_i) \pi(\bm{b}_i) \right] d{v}_i d\bm{b}_i ,
% \end{equation}

\begin{equation}
\pi(D_i \mid \bm{\vartheta}) = \int_{\bm{b}_i} \int_{v_i} \pi(T_i, \delta_i \mid \bm{\theta}_i) \left[ \prod_{k=1}^K \prod_{j=1}^{n_{ik}} \pi(Y_{ijk} \mid \bm{\theta}_i) \pi(\bm{b}_i \mid \bm{\Sigma})\right]  \pi(v_i \mid \bm{\varpi}) \, dv_i \, d\bm{b}_i,
\end{equation}

where $\pi(T_i, \delta_i \mid \bm{\theta}_i) = h_i(T_i \mid \bm{\theta}_i)^{\delta_i} \exp \left( -\int_0^{T_i} h_i(u \mid \bm{\theta}_i) \, du\right)$ corresponds to the likelihood contribution from the survival component, based on the hazard function presented in Equation \eqref{eq:individual_risk}; the likelihood contribution for the $k-th$ biomarker's submodel is given by $\pi(Y_{ijk} \mid \bm{\theta}_i) = \left(2\pi\sigma_{\varepsilon_k}^2 \right)^{-1/2} \exp\left\{ - (1/2\sigma_{\varepsilon_k}^2)   (Y_{ijk} - \eta^{L}_{ijk})^2 \right\}$; and $\pi(\bm{b}_{i})$ is the Gaussian density of the random effects.

\subsection{Integrated nested Laplace approximation}

% Joint models under Gaussian random effects are commonly applied, mainly because the variance-covariance matrix ($\Sigma_{\bm{b}}$) provides high interpretability for the variability and correlations of random effects related to subject-level measurements \cite{hickey2018joint}. From this perspective, 

\cite{alvares2024bayesian} and \cite{rustand2024fast} discuss joint models under Gaussian random effects the formulation within the class of latent Gaussian models, thus allowing the application of the integrated nested Laplace approximation (INLA) methodology. The joint model is expressed under a hierarchical structure with three layers:($i$) the likelihood function of the observed data, assumed to be conditionally independent; ($ii$) the latent field $\bm{\mathcal{X}}$, which contains parameters of the joint model assumed to follow a Gaussian prior distribution; and ($iii$) a set of hyperparameters $\bm{\varphi}$ containing non-Gaussian likelihood parameters and components that control the latent field.

We decompose the full parameter $\bm{\theta}$ vector into two subvectors: the Gaussian latent field $\bm{\mathcal{X}} = (\bm{b}, \bm{v}, \bm{\beta}, \bm{\psi}, \gamma_{0})$ and the set of hyperparameters $\bm{\varphi} = \left( \alpha, \bm{\gamma}, \bm{\sigma}_{\varepsilon}, \varpi, \bm{\Sigma} \right)$. 

In the latent field, $\bm{b}$ is the vector of random effects, $\bm{v}$ is the vector of sample's frailties, $\bm{\beta}$ and $\bm{\psi}$ are the fixed effects for the longitudinal and survival processes, respectively, and $\gamma_{0}$ is the baseline risk parameter in the baseline defective Gompertz distribution. For the set of hyperparameters: $\alpha$ is the shape parameter of the defective Gompertz distribution; $\bm{\sigma}_{\varepsilon} = ({\sigma}_{\varepsilon_{1}}, \dots, {\sigma}_{\varepsilon_{k}})$ contains the standard deviations of the measurement errors for the $K$ biomarkers; $\bm{\gamma} = (\bm{\gamma}_{1}, \dots, \bm{\gamma}_{K})$ contains the association coefficients between the $K$ biomarkers and the survival process; $\varpi$ is the standard deviation of the frailty term; and $\bm{\Sigma}$ contains the parameters that control the latent field.

We assume a Gaussian prior for the random effects, i.e, $\bm{b}_{i} \sim \mathcal{N}(\bm{0}, \bm{\Sigma})$, where $\bm{Q}_{\bm{b}} = \bm{\Sigma}^{-1}$ is the precision matrix in the Gaussian multivariate distribution, containing the precision and correlation hyperparmeters $\bm{\tau}_{\bm{b}}$. By definition, the vector of unobserved frailties $\bm{v}$ follows a mean-zero multivariate Gaussian distribution with standard deviation $\varpi$. Additionally,

\begin{align}
    \bm{\beta} &\sim \mathcal{N}\left(\mathbf{0}, \tau_{\bm{\beta}}^{-1} I\right), \nonumber \\
    \bm{\psi} &\sim \mathcal{N}\left(\mathbf{0}, \tau_{\bm{\psi}}^{-1} I\right), \nonumber \\
    % \bm{\gamma} &\sim \mathcal{N}\left(\mathbf{0}, \tau_{\bm{\gamma}}^{-1} I\right), \nonumber \\
    \gamma_0 &\sim \mathcal{N}\left(0, 1/\tau_{\gamma_0}\right).\nonumber
\end{align}

Then $\bm{\mathcal{X}}$ forms a Gaussian Markov random field with a sparse precision matrix $Q(\bm{\varphi})$, i.e, $\mathcal{X} \sim \mathcal{N}(\mathbf{0}, Q^{-1}(\bm{\varphi}))$.

Assuming independence among the hyperparameters in $\bm{\varphi}$, the joint prior distribution $\pi(\bm{\varphi})$ is given by the product of the following densities:

\begin{align*}
\alpha &\sim \mathcal{N}\left(0,\tau_{\alpha}^{-1}\right),  \nonumber \\
\bm{\gamma} &\sim \mathcal{N}\left(\bm{0},\tau_{\gamma}^{-1} I\right), \nonumber \\
\log\left(1/\sigma_{\varepsilon_{k}}\right) &\sim \mathrm{LogGamma}\left(a_{\varepsilon_{k}},b_{\varepsilon_{k}}\right), \quad k = 1, \dots, K \nonumber\\
\varpi &\sim \mathrm{PC}\left(a_{\varpi},b_{\varpi}\right), \quad \mathbb{P}(\varpi > a_{\varpi}) = b_{\varpi} \nonumber\\
\mathbf{\Sigma}
&\sim \mathrm{Inverse\text{-}Wishart}\left(z,\mathbf{R}\right),
\end{align*}

where $1/\sigma_{\varepsilon_{k}}^{2} = \tau_{\varepsilon_{k}}$ denotes the precision of the residual error for the $k$-th longitudinal biomarker. The parameters $a_{\varepsilon_{k}}$ and $b_{\varepsilon_{k}}$ denote the shape and rate parameters of the Log-Gamma prior (the default option in the \texttt{R-INLA} package), respectively, while $z$ and $\mathbf{R}$ denote the degrees of freedom and scale matrix of the Wishart prior. For the penalized complexity (PC) prior, $a_{\varpi}$ denotes the threshold such that the prior probability of $\varpi$ exceeding this value is $b_{\varpi}$. In the modern formulation of INLA, the linear predictors discussed in the longitudinal and survival submodels $\bm{\eta} = (\bm{\eta}^{L}, \bm{\eta}^{S})$ are not part of the latent field, but they still play an essential role in the estimation process. The $n$ linear predictors are defined as $\bm{\eta} = \mathbf{A} \bm{\mathcal{X}}$, where $\mathbf{A}$ is a sparse design matrix that links the linear predictors to the latent field.

% where $1/\Sigma{\varepsilon_{k}}^{2} = \tau_{\varepsilon_{k}}$ denotes the precision of the residual error for the $k-$th longitudinal biomarker. The parameters $a_{\varepsilon_{k}}$ and $b_{\varepsilon_{k}}$ denote the shape and rate parameters of the Log-Gamma prior (the default option in the \texttt{R-INLA} package), respectively, while $r$ and $\mathbf{R}$ denote the degrees of freedom and scale matrix of the inverse-Wishart prior. For the penalized complexity (PC) prior, $a_{\varpi}$ denotes the threshold such that the prior probability of $\varpi$ exceeding this value is $b_{\varpi}$. In the modern formulation of INLA, the linear predictors dicussed in the longitudinal and survival submodels $\bm{\eta} = (\bm{\eta}^{L}, \bm{\eta}^{S})$ are not part of the latent field, but they still play an essential role in the estimation process. The $n$ linear predictors are defined as $\bm{\eta} = \mathbf{A} \bm{\mathcal{X}}$, where $\mathbf{A}$ is a sparse design matrix that links the linear predictors to the latent field. 

% For the complete dataset $\bm{D}$, given the conditional independence assumption with regard to the random field $\bm{\mathcal{X}}$ and the hyperparameters $\bm{\varphi}$, the likelihood is expressed as 

% $$
% \pi(\bm{D} \mid \bm{\mathcal{X}},  \bm{\varphi}) = \prod_{i=1}^{n}  \pi(D_{i} \mid (\bm{ A \mathcal{X}})_{i},  \bm{\varphi}).
% $$

Given the conditional independence assumption with regard to the random field $\bm{\mathcal{X}}$ and the hyperparameters $\bm{\varphi}$,
the joint posterior distribution is given by 

$$
\pi( \bm{\mathcal{X}},  \bm{\varphi} \mid \bm{D} ) \varpropto \pi(\bm{\varphi}) \, \pi(\bm{\mathcal{X}} \mid  \bm{\varphi}) \, \prod_{i=1}^{n}  \pi(D_{i} \mid (\bm{ A \mathcal{X}})_{i},  \bm{\varphi}).
$$

Instead of producing samples from $\pi( \bm{\mathcal{X}},  \bm{\varphi} \mid \bm{D})$, the goal of INLA is to propose  subsequent approximations for marginal posterior densities $\pi(\mathcal{\varphi}_{j} \mid \bm{D})$ and $\pi(\mathcal{X}_{j} \mid \bm{D})$. The description of how approximations are conducted are described in Appendix \ref{appx2}.

% We decompose the full parameter vector into two subvector, the Gaussian latent field $\mathcal{X} = (\bm{b}, \bm{v}, \bm{\beta}, \bm{\psi}, \gamma_{0})$ and the set of hyperparameters $\bm{\varphi}  = \left( \alpha,  \bm{\gamma}, \bm{\Sigma}_{\varepsilon},  \varpi, \mathbf{\Sigma}_b \right)$ containing the likelihood-specific parameters, such as and variance and covariance of random effects; where $\bm{b}$ is the vector of random effects, $\bm{v}$ is the vector of individual frailties, $\bm{\beta}$ and $\bm{\psi}$ are fixed effects for longitudinal and survival processes, respectively, $\gamma_{0}$ is the baseline risk parameter in the baseline defective Gompertz distribution; $\alpha$ is the shape parameter of the defective Gompertz distribution, $\bm{\gamma}$ são os coeficientes de associacão entre os processos longitudinais e de sobreviovencia,  $\varpi$ é o desvio padrão da fragilidade e  $\mathbf{\Sigma}_b $ são os parametros que controlam o campo latente.

% Since

% Since exp(γ0 + η
% S
% i
% ) > 0, it follows directly that Equation (8) lies within the interval (0, 1). This completes the proof
% and demonstrates that the survival sub-model specified in (5) can be interpreted as added random effects on the scale
% parameter. In other words, the latent intercepts and slopes contribute to the cure fraction of each individual through this
% parameter.

\end{proof}

\section{Simulation}
\label{sec:simulation}

Our simulation study is divided into two parts: the first is dedicated to the asymptotic properties of our model under weakly informative prior distributions, and the second focuses on the model's performance in capturing risk reduction at time points of interest during the follow-up of cancer patients in clinical study ($t_r = (0.5, 1, 3, 5, 10, 15, 20, 25, 30, 35)$). We investigated 1000 Monte Carlo replicates under four sample sizes ($n = 100, 300, 500$, and $1000$). 

For the longitudinal process, we defined the longitudinal measurements under a collection scheme of one monthly measurement over a two-year period for all individuals during the study duration, with missing data occurring only if the failure time (from failure time generation) exceeds the collection time of the longitudinal measurement. The true conditional mean is expressed as

\begin{equation}
    \eta_{ij} = \eta_{ij}(t_{ij}) = \beta_{0} + b_{0i} + (\beta_{1} + b_{1i}) t_{ij} + \beta_{2} x_{1i},
\end{equation}

where $x_{1i} \sim \text{Bernoulli}(0.5)$ is a fixed covariate with coefficient $\beta_{2}$; $\beta_{0}$ is the fixed intercept and $\beta_{1}$ is the fixed time-effect; the random effects $(b_{0i}, b_{1i})$ are generated from a mean-zero bivariate Gaussian distribution with variances $\sigma_{b_{0}}^{2}$ and $\sigma_{b_{1}}^{2}$, respectively, and correlation $\rho$. Then, the longitudinal Gaussian responses are generated as $Y_{ij} \sim \mathcal{N}(\eta_{ij}, \sigma_{\varepsilon}^{2})$. For clarity and simplicity, our analysis focuses on a single longitudinal biomarker, specially to focus on the impact of the biomarker with significant effects in the application presented in Section \ref{sec:application}. Nonetheless, extending the model to handle multiple biomarkers is straightforward.

For the survival sub-model, we define the conditional hazard function as

\begin{equation}
    h_{i}(t \mid w_{1i}, b_{0i}, b_{1i}, v_{i}) = \exp(\gamma_{0} + \alpha t + v_{i} +   w_{1i} \psi_{1} + b_{0i} \gamma_{01} + b_{1i}\gamma_{11}),
\end{equation}

where $w_{1i} \sim \text{Bernoulli}(0.75)$ and we share the individual random effects (intercept and slope).

Based on survival experiments, our aim is to generate failure times conditioned on the cure probability, frailty, time-invariant covariates and latent effects from a given biomarker via the hazard function. We proceed with the following
steps:

\begin{enumerate}
    \item  Generate the value of cure fraction obtained from Theorem  \ref{teo1:st_defective}:
    $$
    p_{i} = \exp \left\{ \frac{1}{\alpha} \exp\left( \gamma_{0} + v_i  +  w_{1i} \psi_{1} + b_{0i} \gamma_{01} + b_{1i}\gamma_{11}  \right) \right\}. 
    $$
    \item Generate $M_{i} \sim \text{Bernoulli}(1 - p_{i})$;
    \item If $M_{i} = 0$ set $t'_{i} = \infty$, otherwise, take $t'_{i}$ as the root of $F(t) = u$ given by

    $$t^{*}_i = \frac{1}{\alpha} \log \left( 1 - \frac{\alpha \log(1 - u)}{\exp(\gamma_0 + v_{i} + w_{1i}\psi_1 + b_{0i}\gamma_{01} + b_{1i}\gamma_{11})} \right),$$
    
    where $u \sim \text{Uniform}(0, 1 - p_i)$;

    \item Generate $c_i \sim \text{Uniform}(0, m_{c})$, where $m_{c}$ controls the censoring rate.

    \item Calculate $T_i = \min(t^{*}_i, c_i)$ and define the event indicator $\delta_i = 1$ if $t_i < c_i$, and $\delta_i = 0$ otherwise.
\end{enumerate}

% We conducted two Monte Carlo experiments under low-informative prior specification. 

For the fixed effects ($\bm{\beta}$), association parameters ($\bm{\gamma}$), time-invariant covariates ($\bm{\psi}$), $\gamma_{0}$ scale parameter from defective Gompertz, zero-mean Gaussian distributions with precision set $0.01$ were assumed for each component. For the precision matrix of the correlated random effects, a Wishart distribution was adopted, $\boldsymbol{\Sigma}^{-1} \sim \mathcal{W}(3, 1)$, with $3$ degrees of freedom and a scale matrix equal to $1$. For the frailty structure, a penalized complexity prior (PC prior) was assigned to the precision parameter, with its calibration based on the standard deviation of the frailty distribution. Specifically, the prior was specified such that the probability that the frailty standard deviation exceeds 1 is 0.05, $\varpi \sim \text{PC}(1, 0.05)$. This specification regularizes the frailty distribution by assigning a high prior probability to values corresponding to plausible individual heterogeneity, while penalizing excessively large deviations.  Further details on the formulation of PC priors are provided in Appendix \ref{appx3}. The precision for longitudinal data has the prior $\log(1/\sigma^{2}_{\varepsilon}) = \tau_{\varepsilon} \sim \text{LogGamma}(1, 0.00005)$. Finally, due to its fundamental role in identifying the cure fraction, the baseline hyperparameter ($\alpha$) was assigned  a zero-mean Gaussian prior with precision of $0.01$, i.e., $\alpha\sim \mathcal{N}(0, \tau = 0.01)$, reflecting greater prior uncertainty for each component.

For the survival data simulation process, the true parameter values were set to $\alpha=-0.10, \gamma_{0} = -2.0, \gamma_{01} = 0.74, \gamma_{11} = 0.50,  \psi_{1} = 0.76$, and $\varpi = 0.50$. For the longitudinal submodel, the chosen fixed effects parameters were $\beta_{0}=-0.26, \beta_{1}=0.15, \beta_{2} = 0.15$, and $\sigma_{\varepsilon} = 0.58$, while the variance components for the subject-specific random effects were set to $\sigma_{b_{0}} = 0.40$ and $\sigma_{b_{1}} = 0.56$, with a correlation of $\rho = -0.46$. There values are close to the application presented in Section \ref{sec:application}. We evaluated the bias of the risk reduction function, $1 - \exp(\alpha t_r)$, at the following clinical times: $t_r = (0.5, 1, 3, 5, 10, 15, 20, 25, 30, 35)$, where $t_r = 0.5$ represents 6 months of follow-up. Given $\alpha = -0.10$, the corresponding values for the nonlinear function is given by $1 - \exp(\alpha t_r) = (0.049, 0.095, 0.259, 0.393, 0.632, 0.777, 0.865, 0.918, 0.950, 0.970)$. 

\begin{figure}[p]
  \centering
  \includegraphics[width=\textwidth, height=1\textheight, keepaspectratio]{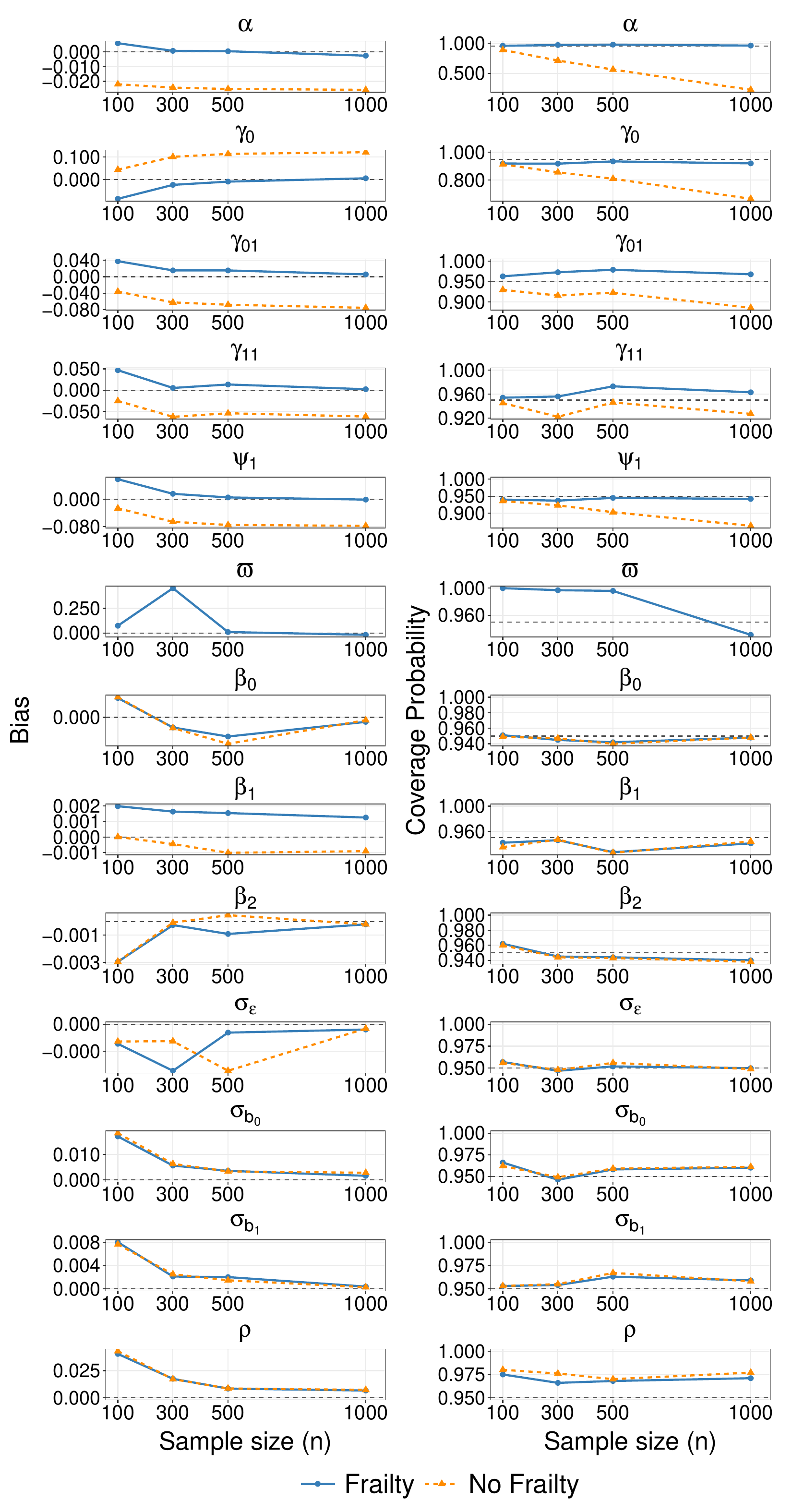}
  \caption{Average bias and coverage probability over 1000 Monte Carlo replicates from the defective joint model under frailty.}
  \label{fig:MC_studies}
\end{figure}

The first part of the study assesses the bias and coverage probability in Monte Carlo replicates for the estimation of the defective Gompertz joint model, considering and ignoring frailty, assuming the outlined  data generating process that includes the frailty term. Figure \ref{fig:MC_studies} displays the bias and coverage probability obtained  over the 1000 Monte Carlo replicates across the evaluated sample ($n = 100, 300, 500, 1000$); the blue line represents the model proposed in this project, whereas the orange line depicts the model introduced by \cite{alvesneto2025new}, which excludes the frailty term. We observe that ignoring the frailty term in a setting characterized by individual heterogeneity yields substantial bias in the survival submodel parameters. Even for a large sample size ($n = 1000$), the misspecification of this term leads, on average, to a substantial distortion in the estimates of the baseline defective Gompertz parameters ($\alpha$ and $\gamma_{0}$) as well as the association parameters ($\gamma_{01}$ and $\gamma_{11}$). In general, for the extension under the frailty term the bias is concentrated around zero for all sample sizes evaluated. Similarly, Figure \ref{fig:MC_studies} also illustrates the coverage probability across the different sample sizes. For the longitudinal process, the values for both structures, with and without the frailty term remain close to the 95\% nominal level. However, for the survival process parameters, the coverage probabilities are exceedingly low under the structure without frailty. Notably, for $\alpha$, the parameter responsible for identifying the cure fraction within the defective Gompertz framework, we observe that the coverage probability is severely affected as the sample size increases, presenting values under the level of 95\%. For the defective joint Gompertz model under the frailty term, the coverage probability is approximately around the level of 95\%, which elucidates that the proposed model provides adequate interval coverage under a weakly informative prior specification.

\begin{figure}[h]
     \centering
     \begin{subfigure}[b]{0.40\textwidth}
         \centering
         \includegraphics[width=7cm]{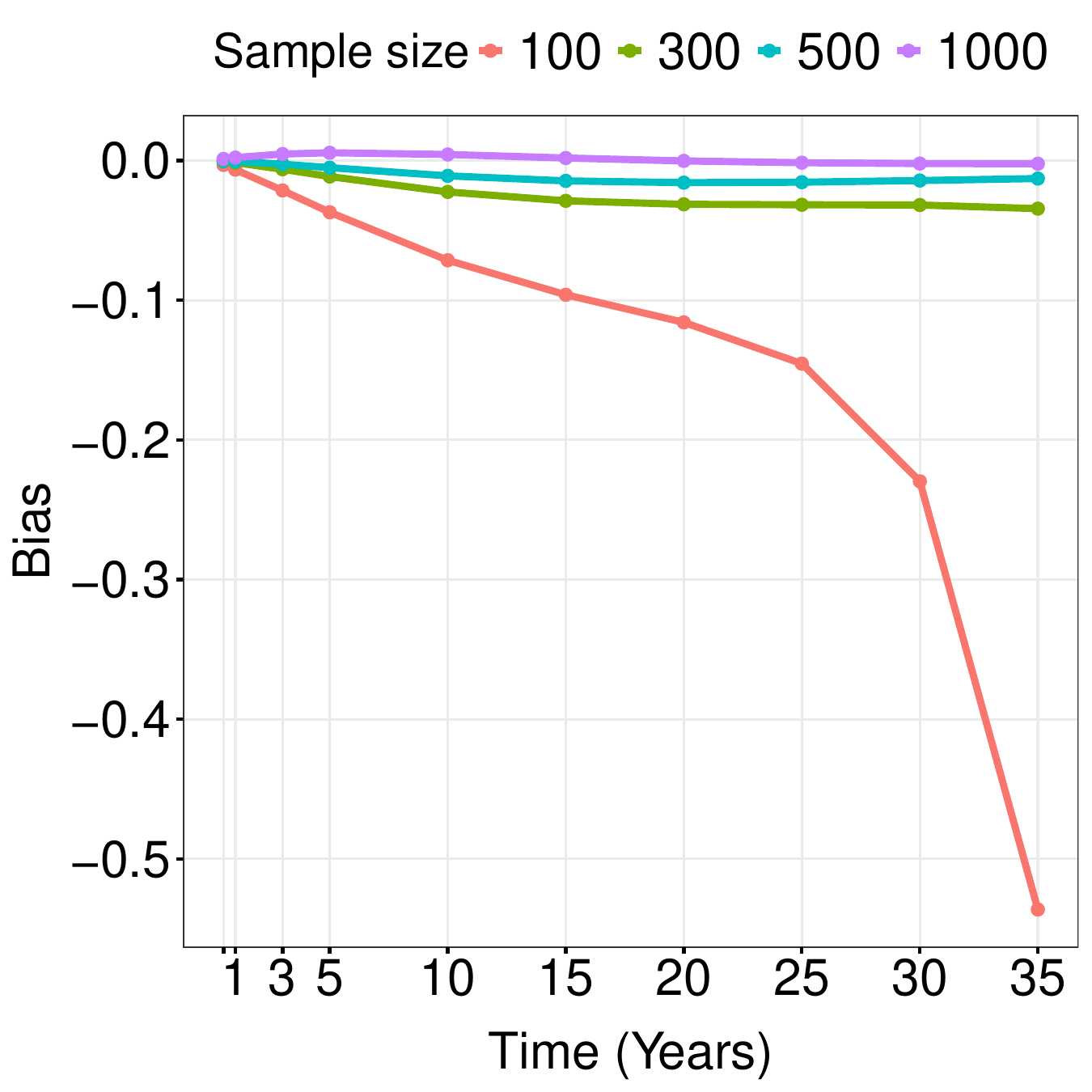}
         \caption{Average bias.}
         \label{fig:oneminus_sims_bias}
     \end{subfigure}
     \hfill 
     \begin{subfigure}[b]{0.45\textwidth}
         \centering
         \includegraphics[width=7cm]{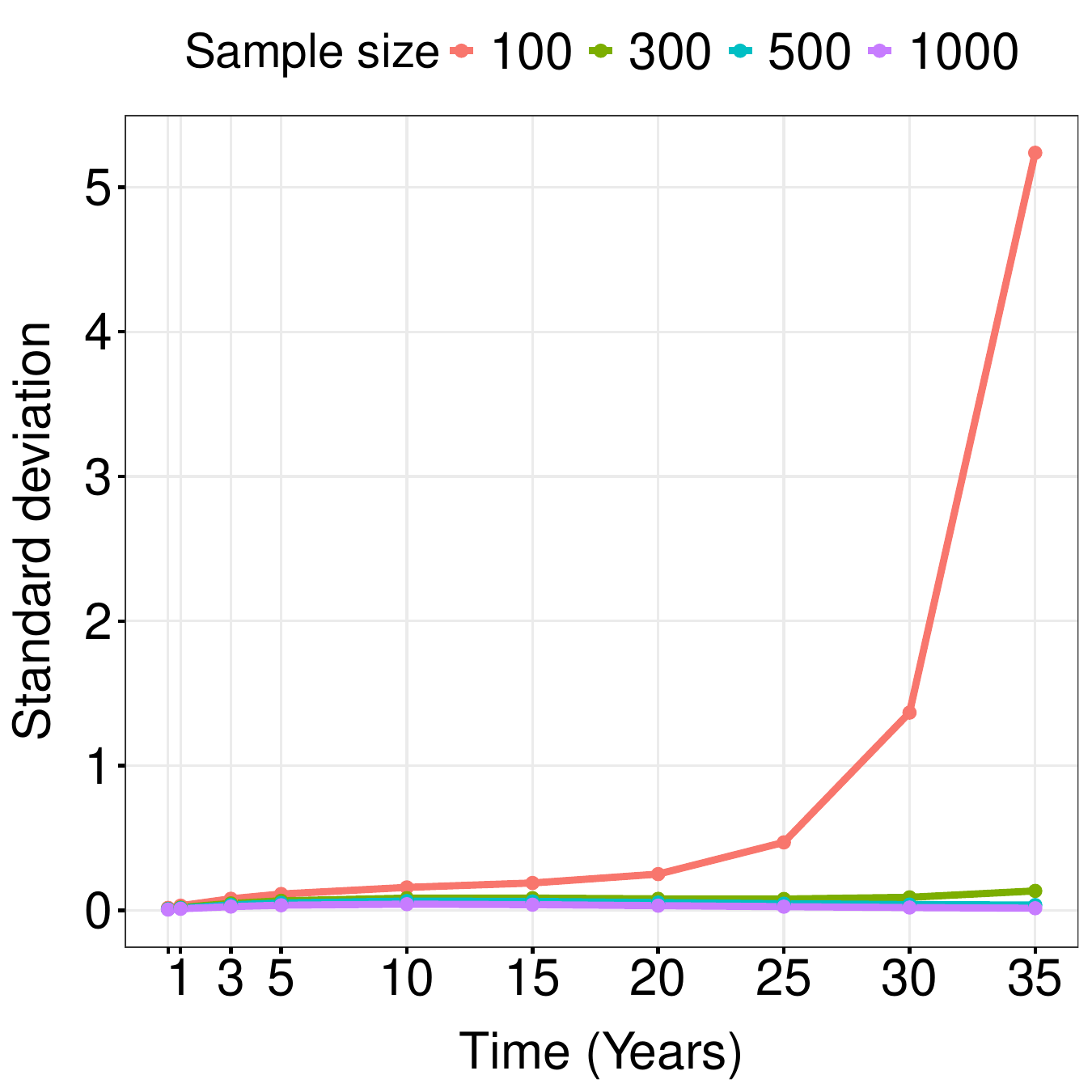}
         \caption{Average standard deviation.}
         \label{fig:oneminus_sims_sd}
     \end{subfigure}
     \caption{Average bias and average standard deviation evaluated at global clinical times ($t_r = (0.5, 1, 2, 3, 5, 10, 15, 20, 25, 30)$) for the risk reduction over 1000 Monte Carlo replicates.}
     \label{fig:evaluation_survival_times}
\end{figure}

Figure \ref{fig:oneminus_sims_bias} presents the investigation of the average bias of 1000 Monte Carlo replicates over clinical times ($t_r$) considering the four sample sizes ($n = 100, 300, 500, 1000$). The values of risk reduction obtained were compared to the true values and the posterior mean of the non-linear function ($1- \exp(\hat{\alpha} t_r)$) obtained from the posterior samples. We can note in Figure \ref{fig:oneminus_sims_bias} the bias' increase for the smallest evaluated sample size ($n = 100$). There is substantial underestimation of the risk reduction, particularly at longer evaluation times. For sample sizes ($n \geq 500$), the average bias of the point estimates of the nonlinear function is closer to zero, indicating satisfactory recovery of posterior means of the true non-linear function. Figure \ref{fig:oneminus_sims_sd} presents the average posterior standard deviations. Similarly, for the smallest sample size considered ($n = 100$), variability tends to increase as the evaluation time increases. For sample sizes of ($n \geq 300$), however, the standard deviations tend to be closer to zero, indicating lower variability in the posterior mean estimates, even at longer evaluation times. This shows that the defective distribution for the joint model can offer interpretations for the evaluation of initial risk reduction when the number of participants in clinical trials is above 300.

\section{Application}
\label{sec:application}
\subsection{Clinical context}

Breast cancer is one of the most prevalent malignant neoplasms among the female population globally \citep{hortobagyi2005global, ferlay2010estimates, sharma2021global, giaquinto2022breast, bray2024global}. Recent therapeutic advances have significantly increased survival rates, particularly when the disease is diagnosed in its early stages \citep{
greenberg1996long,mansi1999outcome,cheng2012improvement,kim2021current}. Consequently, early detection remains a critical determinant for effective clinical intervention and the potential to achieve a cure or long-term survival rates.

The standard gold diagnostic modalities for breast cancer include two-dimensional and three-dimensional radiography, which rely on radiological interpretation for tumor detection \citep{mandelblatt2009effects, onega2016facility}. However, for patients under the age of 40, these diagnostic tools exhibit a high rate of false positives and are notably limited when evaluating patients with dense breast tissue \citep{yankaskas2010performance}. Furthermore, mammography is frequently reported by patients as an uncomfortable procedure, there is a critical need for the development of less invasive methods to accurately monitor tumor growth. A non-invasive approach to inferring tumor growth dynamics involves the monitoring of biomarkers in diagnosed patients. Within the medical literature, two established biomarkers frequently associated with breast cancer are Carcinoembryonic Antigen (CEA) and Cancer Antigen 15-3 (CA 15-3) \citep{fu2016assessing, hasan2022diagnostic}. CEA is a more general indicator of cancer evolution, serving as a broad-spectrum tumor marker expressed by various neoplastic cells, rendering it critical for the diagnosis and longitudinal monitoring of multiple malignancies \citep{gold1978carcinoembryonic, grunnet2012carcinoembryonic}. Meanwhile, CA 15-3 is more related to the evolution of breast cancer, detecting not only malignancy and metastatic phases  but also in benign conditions, providing a a comprehensive patient history, physical examination, and supplementary investigations \citep{stieber2015diagnostic, uygur2021utility}. 

To date, the medical literature lacks studies evaluating the longitudinal trajectories of biomarkers in populations that present a cure fraction. It is well known that medical advances have significantly improved patient health outcomes; therefore, in censored survival data, there is the possibility that right-censored observations actually represent the cure of the disease. For this reason, the research question of this study focuses on the evaluation of joint models with a cure fraction in scenarios where the effect of individual frailty is combined with the impact of biomarkers. We address the lack of available clinical covariates and investigate how the variation in individual longitudinal trajectories affects the cure probability in a mixed population of cured and susceptible (non-cured) patients.

\subsection{Dataset}

The MSK-CHORD (Memorial Sloan Kettering - Clinicogenomic Harmonized Oncologic Real-world Dataset) comprises clinicogenomic data from patients diagnosed with five distinct malignancies: non-small-cell lung, breast, colorectal, prostate, and pancreatic cancer \citep{MSK-CHORD2024}. MSK-CHORD represents an evolution of the Project GENIE (Genomics Evidence Neoplasia Information Exchange) from the AACR (American Association for Cancer Research) \citep{GENIE2022AACR}, integrated with longitudinal data from the MSK-IMPACT (Integrated Mutation Profiling of Actionable Cancer Targets) platform. While Project GENIE was established to address the statistical limitations of small-scale genomic studies by consolidating clinical records with molecular profiles, MSK-IMPACT contributes high-depth targeted gene sequencing. The full dataset is available on the platform cBioPortal for cancer genomics \citep{cerami2012cbio, gao2013integrative, de2023analysis}.

Patients were enrolled through a continuous, non-randomized sampling process (consecutive sampling cohort), under a shared consent. The data acquisition adhered to Institutional Review Board (IRB) guidelines and prospective sequencing protocols. The dataset includes a temporal cutoff of September 9, 2023; consequently, any patient surviving from the study's inception through the data snapshot was subject to right-censoring. Natural Language Processing (NLP) models were employed to extract unstructured text from medical prescriptions and clinical charts. While this dataset has been reported in numerous clinical studies \citep{okun2025met,szilvasi2026anatomical}, it has not yet been utilized in joint or long-term modeling applications.

% Additionally, \cite{MSK-CHORD2024} aimed to use approximately 70000 clinical notes and electronic health records to analyze patient medical histories and symptomatic complaints during the medical diagnostic to facilitate disease classification, feature extraction, and the prediction of future diagnostic timelines. 

Among the five cancer types registered in the MSK-CHORD database, our study focuses on the breast cancer cohort, particularly the clinical profile of patients showing negative outcomes for both hormone receptor (HR) and human epidermal growth factor receptor 2 (HER2), corresponding to triple-negative breast cancer (TNBC) profile. In the MSK-CHORD database, HR and HER2 represent patient-level overall receptor statuses inferred via pretrained classifiers applied to the clinician notes chronologically closest to genomic sequencing \citep{MSK-CHORD2024}. Additionally, the selection criteria for our study required patients to have both longitudinal biomarkers, CEA and CA 15-3, measured after genetic sequencing, resulting in a final sample of 475 patients. The censoring proportion is approximately 0.419, reflecting a total of 276 deaths due to breast cancer. The survival time is defined as the time elapsed between the initiation of genetic sequencing and death in patients with triple-negative breast cancer.

In the observed sample, 224 (47.16\%) patients received medication or treatment prior to genetic sequencing, whereas 168 (35.37\%) did not and 83 (17.47\%) had an unknown status. Although male breast cancer is rare, the sample includes 3 male patients (0.63\%). Regarding age at diagnosis, 340 (71.58\%) were 65 years old or younger and 135 (28.42\%) were older than 65 years.

Figure \ref{fig:survival_curve_breast_cancer} presents the nonparametric Kaplan--Meier survival estimates stratified into three groups of patients: those who received some form of treatment or medication before entering the study, those who did not, and those with unknown treatment status. The nonparametric survival curves reveal distinct patterns according to treatment status prior to genetic sequencing. Patients with unknown status exhibit a steeper decline in survival, reflecting a high accumulation of events during follow-up. In contrast, both the previously treated and untreated groups reach a clear plateau. Their corresponding survival curves stabilize from year 5 through year 10 of follow-up, suggesting the presence of a cured fraction in both groups. Furthermore, among triple-negative breast cancer patients, those who did not receive prior medication or other treatments show higher survival than those who received prior interventions.

Regarding the covariates for the longitudinal biomarkers, both biomarkers (CEA and CA 15-3) includes a binary indicator for whether the patient is 65 years of age or younger. Overall, there are 5851 longitudinal observations for the CEA biomarker and 6028 observations for CA 15-3. Table \ref{tab:biomarkers_summary} summarizes some descriptive measures of biomarkers and the logarithm transformation considered in this work due to extreme values and high variance detected.

\begin{table}[h]
    \centering
    \caption{Summary statistics of biomarkers CEA, $\log \text{CEA} $, CA 15-3, and $\log \text{CA 15-3}$ in patients with TNBC.}
    \begin{tabular}{lcccccccc}
        \hline
        Biomarker        & Observations & Mean    & SD      & Median & Q1     & Q3     & Minimum & Maximum   \\ \hline
        CEA              & 5851         & 35.862  & 298.268 & 3.000  & 1.800  & 5.600  & 0.500   & 13349.300 \\ 
        $\log$ CEA       & 5851         & 1.400   & 1.332   & 1.099  & 0.588  & 1.723  & -0.693  & 9.499     \\ \hline
        CA 15-3          & 6028         & 93.485  & 716.540 & 23.000 & 14.000 & 45.000 & 1.000   & 46551.000 \\ 
        $\log$ CA 15-3   & 6028         & 3.389   & 1.126   & 3.135  & 2.639  & 3.807  & 0.000   & 10.748    \\ \hline
    \end{tabular}
    \label{tab:biomarkers_summary}
\end{table}

% As depicted in Figure \ref{fig:g3_KM_breast}, a plateau becomes evident after eight years of follow-up. Figure \ref{fig:g3_KM_breast} illustrates the non-parametric survival curve following the application of inclusion criteria to the initial cohort of 5,368 patients. The selection criteria for our study required patients to present jointly two longitudinal measurements: CEA and CA 15-3, collected subsequent to genetic sequencing. Our study investigates a final cohort of 915 patients in the primary stage of breast cancer. Although breast cancer is rare in men, our resulting sample includes 10 male patients diagnosed with the malignancy.

\subsection{Joint modeling for TNBC}

Assuming conditional independence between the biomarkers $\log {\text{CEA}}_{ij}$ and $\log {\text{CA 15-3}}_{ij}$ given the subject-specific random effects $\boldsymbol{b}_{i}$, the longitudinal outcomes are modeled as

$$\begin{pmatrix} \log {\text{CEA}}_{ij} \\ \log {\text{CA 15-3}}_{ij} \end{pmatrix} \Bigg| \boldsymbol{b}_{i} \sim \mathcal{N}_{2} \left( \begin{pmatrix} \eta^{L}_{ij1} \\ \eta^{L}_{ij2} \end{pmatrix}, \begin{pmatrix} \sigma^2_{\varepsilon_{1}} & 0 \\ 0 & \sigma^2_{\varepsilon_{2}} \end{pmatrix} \right)$$

\noindent where each longitudinal trajectory mean is modeled as

$$
\eta^{L}_{ij1} = \mathbb{E} (\log {\text{CEA}}_{ij}) = (\beta_{01 } + b_{01 i }) + (\beta_{11} + b_{11 i }) \, t_{ij1} + \beta_{(\text{Age} \leq 65)1} \, X_{i(\text{Age} \leq 65)},
$$

$$
\eta^{L}_{ij2} =  \mathbb{E} (\log {\text{CA 15-3}}_{ij}) = (\beta_{02} + b_{02 i }) + (\beta_{12} + b_{12 i }) \, t_{ij2} + \beta_{(\text{Age} \leq 65)2} \, X_{i(\text{Age} \leq 65)}.
$$

where $X_{(\text{Age} \leq 65)}$ is a dichotomous covariate indicating whether the individual is 65 years old or younger. This threshold was chosen due to clinical studies have shown that the values of CEA and CA 15-3 tends to be higher in patients aged over 65 years with a relapse of breast cancer than those classified as  disease-free \citep{lumachi2010hormone, lumachi2010relationship}. In the linear predictor  $\eta^{L}_{ij1}$ and $\eta^{L}_{ij2}$, the binary  indicator $X_{i(\text{Age} \leq 65)}$ introduces a constant vertical shift in the expected trajectory of $\log {\text{CEA}}_{ij}$ and $\log {\text{CA 15-3}}_{ij}$ over time. 

For the vectors of random effects ($\boldsymbol{b}_{i} = (b_{01 i }, b_{11 i }, b_{02 i }, b_{12 i })^{\top}$), 

$$
\boldsymbol{b}_{i} \sim \mathcal{N}_{4}(\boldsymbol{0}, \bm{\Sigma}), 
$$

$$
\bm{\Sigma} = \begin{pmatrix}
\sigma^2_{b_{01}} &  &  &  \\
\rho_{(b_{01},b_{11})}\sigma_{b_{01}}\sigma_{b_{11}} & \sigma^2_{b_{11}} &  &  \\
\rho_{(b_{01},b_{02})}\sigma_{b_{01}}\sigma_{b_{02}} & \rho_{(b_{11},b_{02})}\sigma_{b_{11}}\sigma_{b_{02}} & \sigma^2_{b_{02}} &  \\
\rho_{(b_{01},b_{12})}\sigma_{b_{01}}\sigma_{b_{12}} & \rho_{(b_{11},b_{12})}\sigma_{b_{11}}\sigma_{b_{12}} & \rho_{(b_{02},b_{12})}\sigma_{b_{02}}\sigma_{b_{12}} & \sigma^2_{b_{12}}
\end{pmatrix}.
$$

For the survival submodel, we express the individual risk for the $i-$th observation in the shared random effects structure and assuming the defective Gompertz distribution as baseline and we include a frailty effect ($v_i \in \mathbb{R}$),

$$
h_{i}(t \mid \boldsymbol{w}_{i}, \boldsymbol{b}_{i}, v_{i}) = \exp(\alpha t + \gamma_{0}+ v_{i} +w_{(\text{PM})_{i}} \psi_{(\text{PM})}  + w_{(\text{Unknown})_{i}} \psi_{(\text{Unknown})} + \gamma_{01}  b_{01 i } + \gamma_{11}  b_{11 i } + \gamma_{02}  b_{02 i } + \gamma_{12}  b_{12 i }),
$$

where $w_{(\text{PM})_{i}}$ and $w_{(\text{Unknown})_{i}}$ are dummy variables equal to 1 if the $i$-th individual received medication, chemotherapy, or radiotherapy before study entry or had unknown prior treatment status, respectively, and 0 otherwise, with untreated patients serving as the reference category.

Based on the scenario of low prior information presented in Section \ref{sec:simulation}, and the greater degree of uncertainty regarding the MSK-CHORD trial, the following configurations were utilized for the joint prior distribution: For the fixed effects ($\bm{\beta}$), the association parameters ($\bm{\gamma}$), the time-invariant covariates ($\bm{\psi}$), and the scale parameter $\gamma_{0}$ of the defective Gompertz distribution, Gaussian priors with a mean of zero and a precision of $0.01$ were assumed for each component. For the precision matrix of the correlated random effects, a Wishart distribution was adopted, $\bm{\Sigma}^{-1} \sim \mathcal{W}(5, 1)$, with $5$ degrees of freedom (accounting for the four random effects) and a scale matrix equal to $1$. For the frailty structure, a PC prior was incorporated for the precision, parameterized such that the probability of the standard deviation exceeding $1$ is $0.05$, expressed as $\varpi \sim \text{PC}(1, 0.05)$. The precision of the longitudinal data was assigned a log-gamma prior, given by $\log(1/\sigma^{2}_{\varepsilon}) = \tau_{\varepsilon} \sim \text{LogGamma}(1, 0.00005)$. Finally, due to its fundamental role in identifying the cure fraction, the baseline hyperparameter ($\alpha$) was assigned a Gaussian prior with a mean of zero and a precision of $0.01$, i.e., $\alpha \sim \mathcal{N}(0, \tau = 0.01)$, reflecting a greater degree of prior uncertainty.

Table \ref{tab:joint_model} presents the inferential summary of the estimation of our trivariate joint model ($\log \text{CEA}$, $\log \text{CA 15-3}$, time-to-event death), applied to the dataset of patients with triple-negative breast cancer. The joint model under a frailty term assumed a defective form given the posterior mean of $\alpha$, $\hat{\alpha} = -0.122 $), with 95\% credible interval given by ($-0.225, -0.018$), indicating significant results for the presence of long-term survivals in the observed sample of patients with TNBC.

\begin{table}[t]
\centering
\caption{Inferential summary of the defective joint model applied to breast cancer data.}
\begin{tabular}{lccc}
\toprule
\textbf{Parameter} & \textbf{Mean} & \textbf{SD} & \textbf{95\% CI} \\
\midrule
\multicolumn{4}{l}{\textbf{Survival}} \\ \hline

\quad $\alpha$ & -0.122 & 0.053 & (-0.225, -0.018) \\
\quad $\gamma_{0}$ & -1.206 & 0.109 & (-1.420, -0.993) \\
\quad $ \psi_{(\text{PM})}$ & 0.308 & 0.150 & (0.014, 0.603) \\
\quad $ \psi_{(\text{Unknown})}$ & 0.593 & 0.166 & (0.267, 0.920) \\

\quad $\gamma_{01}$ & 0.005 & 0.060 & (-0.114, 0.124) \\
\quad $\gamma_{11}$ & 0.209 & 0.185 & (-0.151, 0.579) \\
\quad $\gamma_{02}$ & 0.371 & 0.077 & (0.219, 0.522) \\
\quad $\gamma_{12}$ & 0.525 & 0.182 & (0.163, 0.878) \\ \hline

\multicolumn{4}{l}{\textbf{Frailty standard deviation}} \\ \hline

\quad $\varpi$ & 0.394 & 0.064 & (0.287, 0.537) \\ \hline

\multicolumn{4}{l}{\textbf{$\log$ CEA}} \\ \hline

\quad $\beta_{01}$ & 1.463 & 0.119 & (1.230, 1.696) \\
\quad $\beta_{11}$ & 0.437 & 0.049 & (0.340, 0.533) \\
\quad $\beta_{(\text{Age} \leq 65)1}$ & -0.202 & 0.140 & (-0.477, 0.073) \\
\quad $\sigma_{\varepsilon_{1}}$ & 0.366 & 0.004 & (0.358, 0.373) \\ \hline

\multicolumn{4}{l}{\textbf{$\log$ CA 15-3}} \\ \hline

\quad $\beta_{02}$ & 3.404 & 0.099 & (3.209, 3.598) \\
\quad $\beta_{12}$ & 0.384 & 0.051 & (0.284, 0.484) \\
\quad $\beta_{(\text{Age} \leq 65)2}$ & -0.102 & 0.114 & (-0.325, 0.121) \\
\quad $\sigma_{\varepsilon_{2}}$ & 0.375 & 0.004 & (0.368, 0.383) \\ \hline

\multicolumn{4}{l}{\textbf{Random effects ($\bm{\Sigma}$)}} \\ \hline

\quad $\sigma_{b01}$ & 1.368 & 0.048 & (1.275, 1.465) \\
\quad $\sigma_{b11}$ & 0.852 & 0.048 & (0.760, 0.950) \\
\quad $\sigma_{b02}$ & 1.183 & 0.041 & (1.106, 1.265) \\
\quad $\sigma_{b12}$ & 0.882 & 0.048 & (0.787, 0.981) \\

\quad $\rho_{(b01,b11)}$ & 0.118 & 0.066 & (-0.012, 0.249) \\
\quad $\rho_{(b01,b02)}$ & 0.575 & 0.034 & (0.503, 0.640) \\
\quad $\rho_{(b01,b12)}$ & -0.008 & 0.067 & (-0.140, 0.123) \\
\quad $\rho_{(b11,b02)}$ & 0.093 & 0.067 & (-0.040, 0.222) \\
\quad $\rho_{(b11,b12)}$ & 0.773 & 0.034 & (0.699, 0.832) \\
\quad $\rho_{(b02,b12)}$ & -0.130 & 0.065 & (-0.255, -0.005) \\
\bottomrule
\end{tabular}
\label{tab:joint_model}
\end{table}

 The estimated coefficient for the group of patients with a history of previous treatments, including medication, chemotherapy, or radiotherapy, was $\hat{\psi}_{(\text{PM})} = 0.308$, 95\% CI: ($0.014, 0.603$). For the conditional hazard, being exposed to treatment or medication before the beginning of the study increases the risk of death to breast cancer. For the individual probability of cure ($p_i$), presented in Equation~\ref{eq:individual_cure_fraction}, the simplicity of a single binary covariate in the survival process and the properties of exponentiation allow individuals to exhibit two distinct cure profiles, $p_{i (\text{no PM})} = \exp\left\{ \alpha^{-1} \exp\left(\gamma_0 + v_i + \sum_{k=1}^{K} \bm{b}_{ik}^{\top}\bm{\gamma}_k\right) \right\}$ and $p_{i(\text{PM})} = \exp\left\{ \alpha^{-1} \exp\left(\gamma_0 + v_i +\psi_{(\text{PM})} + \sum_{k=1}^{K} \bm{b}_{ik}^{\top}\bm{\gamma}_k\right) \right\}$, which can be related as $$p_{i (\text{PM})} = \left(p_{i (\text{no PM})}\right)^{\exp(\psi_{(\text{PM})})}.$$ Therefore, when $\psi_{\text{(PM)}} = 0$, there is no difference in the conditional probability of cure between groups. When $\psi_{\text{(PM)}} < 0$, the conditional probability of cure  increases for the group which received prior medications/treatments, since $\exp(\psi_{(\text{PM})}) < 1$ and the baseline conditional probability satisfies $p_{(\text{no PM})} \in (0,1)$. Conversely, when $\psi_{(\text{PM})} > 0$, the conditional probability of cure decreases. Given $\hat{\psi}_{(\text{PM})} = 0.308$, with 95\% credible interval given by ($0.014, 0.603$), the condition of receiving prior medications or treatments before the beginning of the start of genetic sequencing reduces the individual-specific probability of cure. For the group of individuals with unknown status, there is no straightforward interpretation within the clinical context.

Regarding the association parameters linking the longitudinal and survival processes, the effects captured by the random intercept and random slope of the $\log \text{CEA}$ biomarker were not statistically significant. The posterior mean for the regression effect of the random intercept is negative and close to zero ($\hat{\gamma}_{01} = 0.005$) and the effect via posterior mean for the random slope of the longitudinal trajectory is low ($\hat{\gamma}_{11} = 0.209$). For the $\log \text{CA 15-3}$ biomarker, both association parameters, corresponding to the random intercept and random slope, showed positive effects via posterior mean estimates ($\hat{\gamma}_{02} = 0.371$, $\hat{\gamma}_{12} = 0.525$), with significant results in the 95\% credible interval. The estimation reflects the medical literature, which highlights the impact of changes in CA 15-3 for death or cure in breast cancer \citep{hasan2022diagnostic}.

The standard deviation of the frailty distribution represents the degree of heterogeneity among individuals in the observed sample. It indicates the magnitude of variation in the underlying risk across individuals after accounting for the endogenous and exogenous covariates included in the model. For the posterior mean estimate ($\hat{\varpi} = 0.394$) and due to gaussian assumption for each individual frailty, values near the 2.5th percentile are expected to have a hazard rate equal to $\exp(-1.96 \times 0.394) = 0.462$ times that of individuals with frailty close to the median value ($v_i = 0$). Conversely, individuals with frailty values near the 97.5th percentile have a hazard rate $\exp(1.96 \times 0.492) = 2.164$ times higher than individuals in the median frailty group. The results indicate a certain degree of unobserved heterogeneity, possibly due to omitted clinical covariates or unmeasured biomarkers. Specifically, the risk of the event of interest may vary by approximately $2.164/0.462 = 4.684 $ times between the least and most frailty quantities. The upper limit of the 95\% credible interval for the standard deviation of the frailty term reached 0.537, suggesting substantial unobserved heterogeneity among patients.

For the estimated coefficients of the $\log \text{CEA}$ biomarker, the posterior mean of the fixed intercept ($\beta_{01}$) is $1.463 $, corresponding to the expected value when $t=0$ for individuals older than 65 years. On the original scale, this corresponds to $\exp(1.463) = 4.319$, which represents a relatively moderate baseline value. Regarding the time slope ($\beta_{11}$), the 95\% credible interval $(0.340, 0.533)$ indicates a significant effect, indicating a positive population linear increasing trend over time. The effect of the dichotomous covariate ($\text{Age} \leq 65$) was not statistical significant $(-0.477, 0.073)$. \citet{lumachi2010hormone} reported that patients younger than 65 years tend to have lower baseline CEA levels, whereas higher values are more commonly observed among older patients. However, this pattern was not observed in our sample.

For the $\log \text{CA 15-3}$ biomarker, the fixed intercept ($\beta_{02}$) represents the group of patients older than 65 years, without the effect of temporal variation ($t=0$). The posterior mean ($\hat{\beta}_{02} = 3.404$), corresponding to $\exp(3.404) = 30.084$ on the original scale, also indicates a relative high baseline biomarker value for patients with older patients. When the effect of the covariate indicating the younger patients is considered, the median value is $\exp(3.404 - 0.102) = 27.167$, disregarding the effect of time ($t=0$). For the time slope, the trajectory of the $\log \text{CA 15-3}$ biomarker is increasing. The posterior mean ($\hat{\beta}_{12} =0.384 $) indicates a similar growth rate than that observed for point estimate of the $\log \text{CEA}$ biomarker ($\hat{\beta}_{11} = 0.437$).

Regarding the random-effects covariance matrix ($\bm{\Sigma}$), the standard deviations of the random effects were close to 1, highlighting the importance of working on the logarithm scale in the longitudinal submodels. Most correlations were weak. However, a moderate positive correlation was observed between the random intercepts of the two biomarkers, $\log \text{CEA}$ and $\log \text{CA 15-3}$ ($\hat{\rho}_{(b_{01}, b_{02})} = 0.575$), while a strong positive correlation was also observed between the corresponding random slopes ($\hat{\rho}_{(b_{11}, b_{12})} = 0.773$). These results suggest a substantial association between the longitudinal trajectories of the two biomarkers. Specifically, patients exhibiting a steeper increase in $\log \text{CEA}$ also tended to experience a steeper increase in $\log \text{CA 15-3}$ over time. Likewise, individuals with higher baseline levels of one biomarker tended to have higher baseline levels of the other.

The model was fitted without considering the frailty component, the results are available in Table \ref{tab:joint_model_nofrailty} in Appendix \ref{appx1a}. We observed that the defective behavior remained in this model structure, identifying cure fraction. However, alongside the considerable degree of variability observed in the standard deviation of the population frailty ($\hat{\varpi} = 0.394$), the fit shows that the absence of the frailty term can affect the estimation of the regression coefficients for the random effects and the time-invariant covariates considered in the hazard structure. As noted by \cite{balan2020tutorial}, omitting the frailty term can lead to the shrinkage of the estimated coefficients toward zero. For the CEA biomarker, the exclusion of the frailty term shifted the posterior mean of the coefficient associated with the random intercept ($\gamma_{01}$) from 0.005 to -0.002, while the regression coefficient for the random slope ($\gamma_{11}$) decreased from 0.209 to 0.192. For the CA 15-3 biomarker, excluding the frailty effect caused the posterior mean of the regression coefficient for the random intercept ($\gamma_{02}$) estimate to decrease from 0.371 to 0.349, and the random slope ($\gamma_{12}$) estimate from 0.525 to 0.521. For the shape parameter $\alpha$, the difference in the posterior means between the defective joint models including and excluding the frailty term is $-0.122 - (-0.163) = 0.041$. Beyond accounting for the cure fraction in the data, $\alpha$ is the only parameter linked to time $t$ in the individual risk function (Equation \ref{eq:individual_risk}), governing the rate at which risk decays per year. When the frailty term is omitted, the estimated risk dissipates more rapidly.

According to the survival probability conditional on the clinical covariates, frailty, and random effects, as presented in Theorem \ref{teo1:st_defective}, Figure \ref{fig:cures_ind_probabilites_group} in Appendix \ref{appx1} displays the estimated individual cure probabilities, stratified by clinical profile (with or without prior medication or treatment, or unknown status). The population-level expected cure probability was defined as the median of the individual expected cure probabilities computed from $S=1000$ posterior samples, that is,

\begin{equation*}
    \hat{p} = \text{median}_{i = 1, \dots, n} \left\{ \hat{p}_i \right\}= \text{median}_{i = 1, \dots, n} \left\{S^{-1} \sum_{s=1}^{S} \exp \left\{ \frac{1}{\alpha^{(s)}} \exp\left(v_i^{(s)} +  \gamma_{0}^{(s)} + \boldsymbol{w}^\top_{i} \boldsymbol{\psi}^{(s)} + \sum_{k=1}^{K} \boldsymbol{b}_{ik}^{\top (s)} \boldsymbol{\gamma}^{(s)}_{k}  \right) \right\} \right\},
\end{equation*}

% \begin{equation*}
%     \hat{p}_{\text{cens}} = \text{median}_{i \in \mathcal{C}} \left\{ \hat{p}_i \right\} = \text{median}_{i \in \mathcal{C}} \left\{ S^{-1} \sum_{s=1}^{S} \exp \left\{ \frac{1}{\alpha^{(s)}} \exp\left(v_i^{(s)} +  \gamma_{0}^{(s)} + \boldsymbol{w}^\top_{i} \boldsymbol{\psi}^{(s)} + \sum_{k=1}^{K} \boldsymbol{b}_{ik}^{\top (s)} \boldsymbol{\gamma}^{(s)}_{k}  \right) \right\} \right\},
% \end{equation*}

\noindent where $i = 1, \dots, n$ indexes the individuals and $s = 1, \dots, 1000 (S)$ indexes the posterior samples. If the credible interval has a lower limit close to zero, posterior samples generated by INLA may yield positive values of $\alpha$. In this case, the baseline Gompertz distribution is proper, and the individual probability of cure must be equal to zero. Nonetheless, in our application the summary statistics reported maximum values far from zero. 

\begin{figure}[ht]
     \centering
     \begin{subfigure}[b]{0.40\textwidth}
         \centering
         \includegraphics[width=7cm]{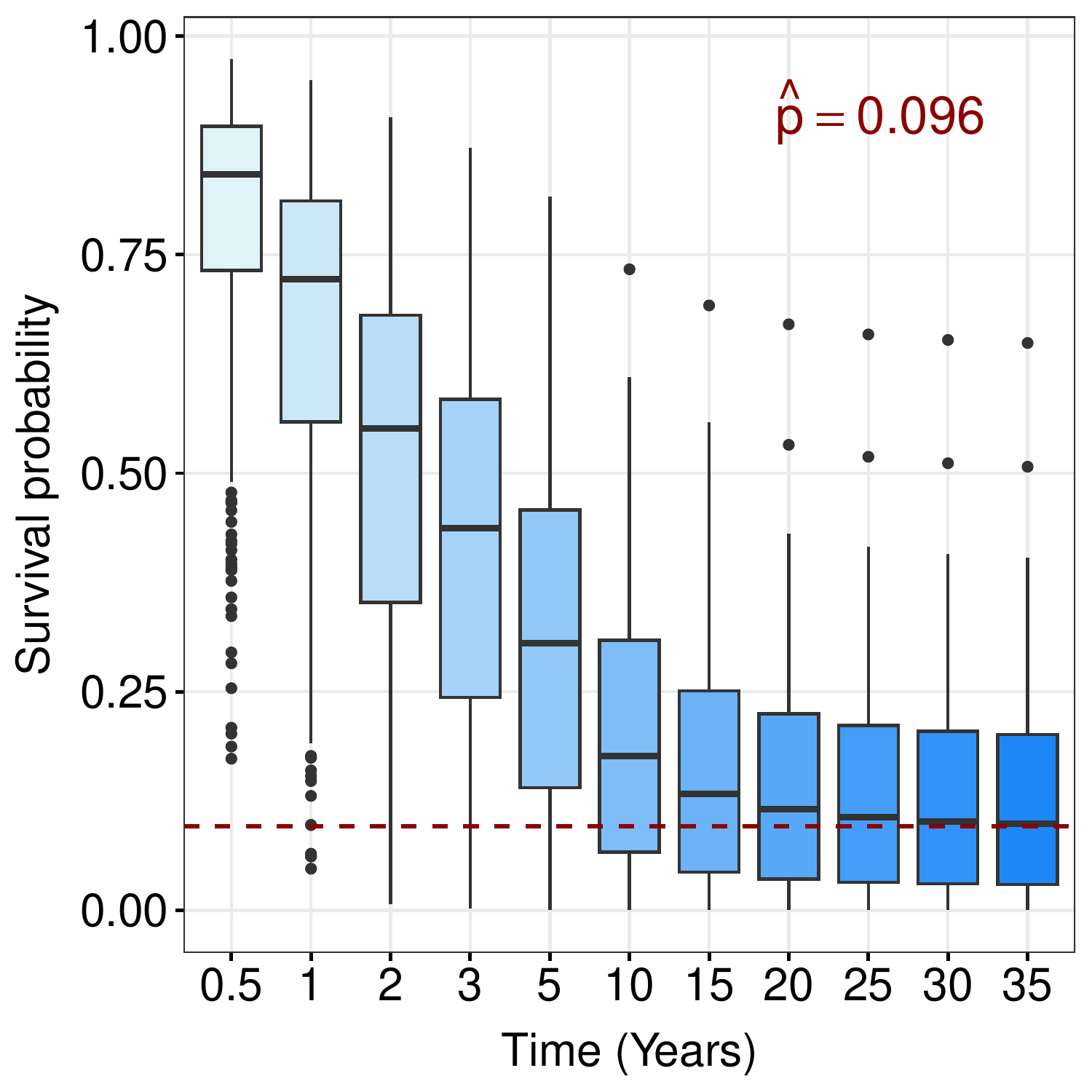}
         \caption{Survival probabilities ($p$).}
         \label{fig:boxplots_survival_probabilities}
     \end{subfigure}
     \hfill 
     \begin{subfigure}[b]{0.45\textwidth}
         \centering
         \includegraphics[width=7cm]{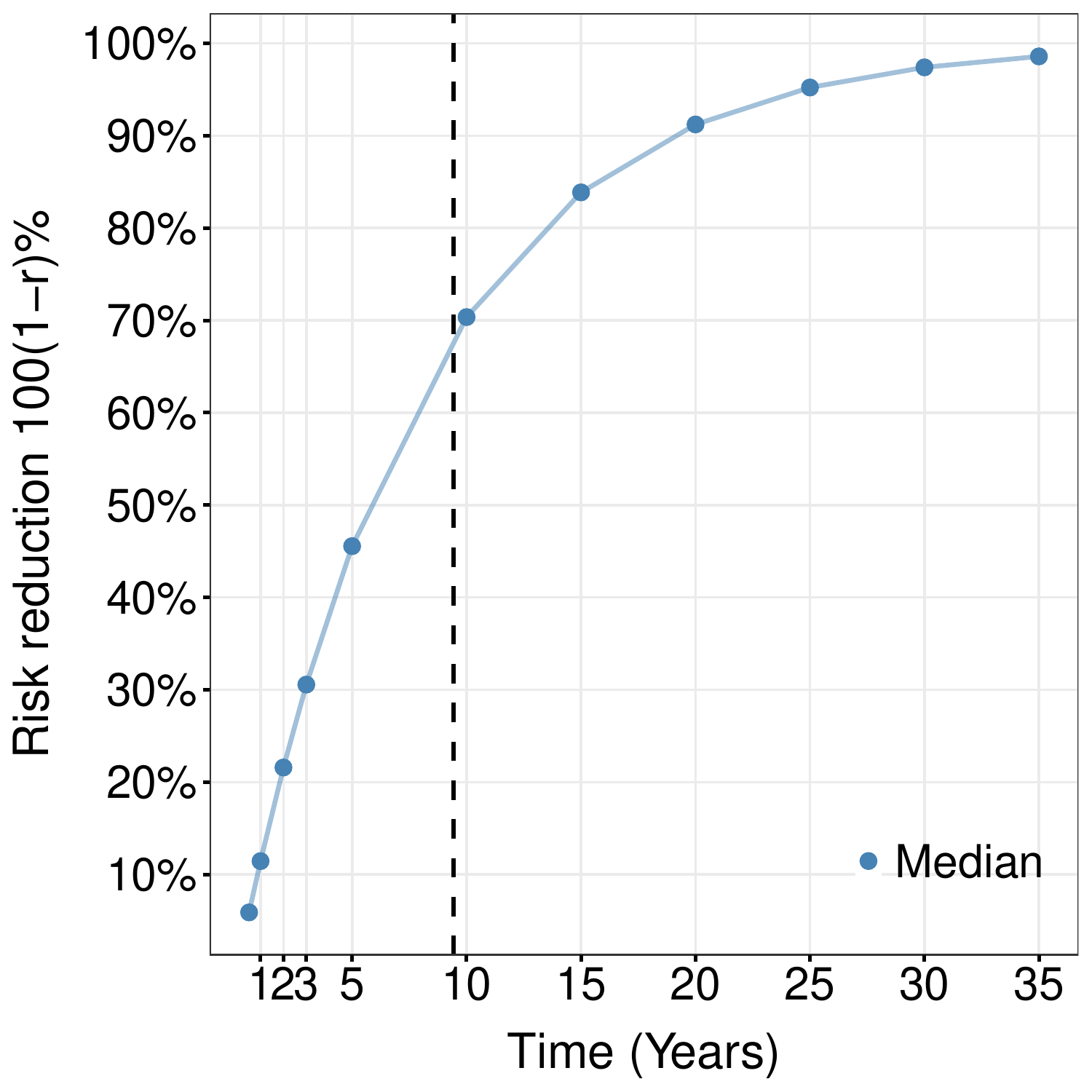}
         \caption{Risk reduction.}
         \label{fig:risk_reduction_years}
     \end{subfigure}
     \caption{Evaluation of survival probabilities (a) and risk reduction (b) over global survival times ($t_r = (0.5, 1, 2, 3, 5, 10, 15, 20, 25, 30)$).}
     \label{fig:evaluation_survival_times}
\end{figure}

In Figure \ref{fig:evaluation_survival_times}, the expected cure probability in the population is estimated as $\hat{p} = 0.096$. Figure \ref{fig:cures_ind_probabilites_group} in Appendix \ref{appx1} provides the cure probabilities stratified by group (no prior medication/treatment, prior medication/treatment, and unknown status). The absence of intervention before the start of the study resulted in a higher median cure probability for patients with TNBC ($\hat{p}_{\text{No prior}} = 0.172$).

Furthermore, given the individual cure probability is defined by the relation $p_i = \lim_{t \rightarrow \infty} S_{i}(t \mid \boldsymbol{w}_{i}, \boldsymbol{b}_{i}, v_{i})$, we evaluated the individual survival function $S_{i}(t)$ for all 475 subjects in the study using the same posterior sample of $\bm{\theta}$ employed to estimate individual cure rates. These evaluations were performed across a set of clinically relevant global time points, $t_r = (0.5, 1, 2, 3, 5, 10, 15, 20, 25, 30, 35)$, where $0.5$ corresponds to six months of follow-up. Subsequently, from the nonlinear evaluations of $S_{i}$ for each subject across the vector $t_r$, we calculated the expected survival probabilities. Figure \ref{fig:boxplots_survival_probabilities} presents boxplots of these survival probabilities over the specified time points. Similarly, to assess risk reduction across these clinically relevant time points, we used the posterior samples of $\bm{\theta}$ to evaluate $100(1 - r)$ as a function of the risk reduction levels $(1-r)$ associated with the global times $t_r$ (Equation \ref{eq:global_time_and_risk_remaining22}).

Figure \ref{fig:evaluation_survival_times} shows after 30 years of follow-up, the median value computed based on the expected individual survival probabilities becomes closer to the estimated global cure probability ($\hat{p} = 0.096$). Thus, evaluating survival near the last observed follow-up time, approximately 10 years (Figure \ref{fig:risk_reduction_years}), is still not sufficient to assess the estimated cure probability in the population via survival function. In Figure \ref{fig:risk_reduction_years}, it worth noticing that close to 10 years (last failure time observed, censored), the parametric joint model revels a median risk reduction close to 70\%. The median risk reduction in comparison to the beginning of the experiment gets close to 100\% after 35 years of observation, revealing the final stage for the reveal of the probability of cure. After 35 years of observation, the patients would be risk-free confirming the immunity or death.

\begin{figure}[ht]
     \centering
     \begin{subfigure}[b]{0.45\textwidth}
         \centering
         \includegraphics[width=7.2cm]{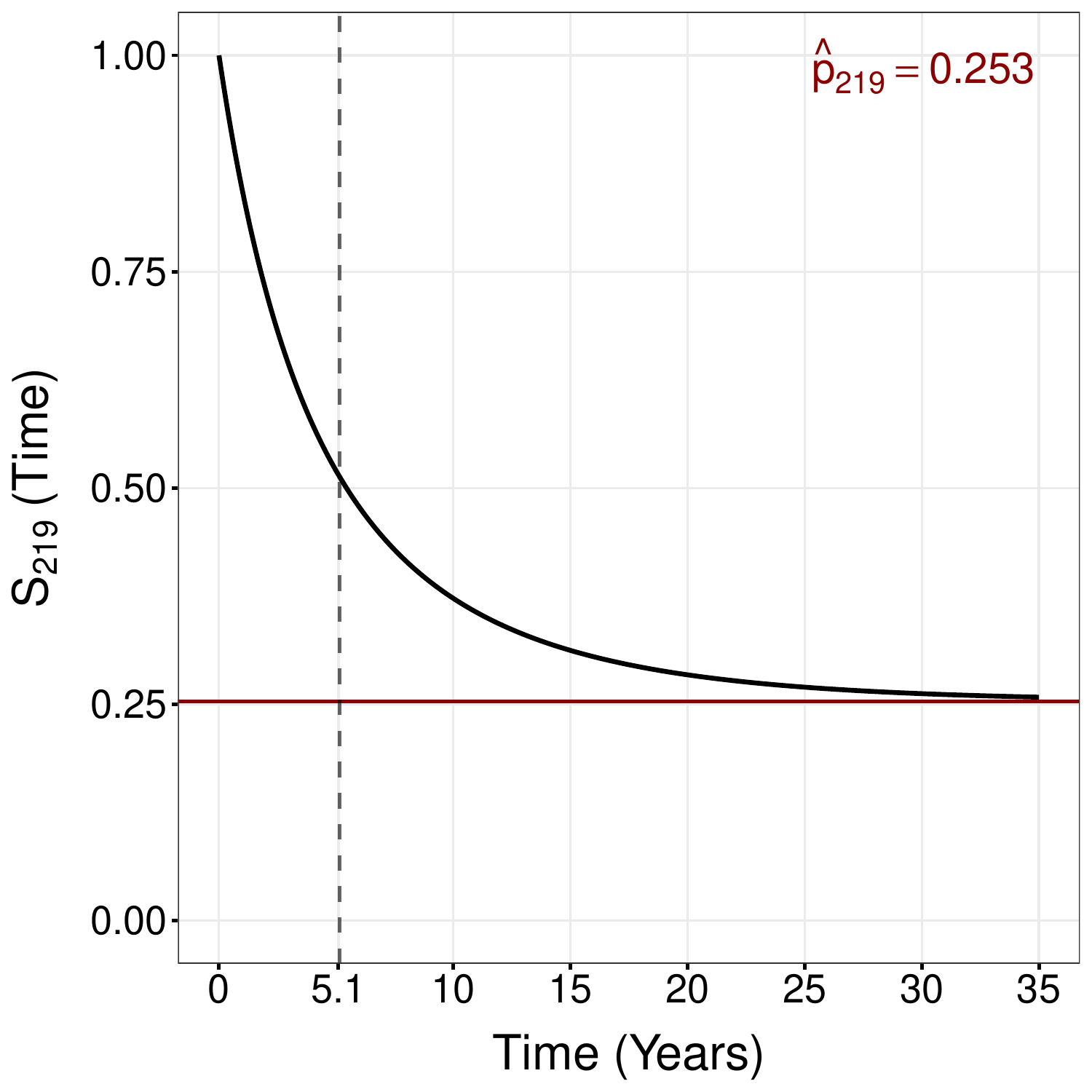}
         \caption{Survival function over time for patient 219.}
         \label{fig:individual_noprior_surv_vs_time}
     \end{subfigure}
     \hspace{0.05cm}
     \begin{subfigure}[b]{0.45\textwidth}
         \centering
         \includegraphics[width=7.2cm]{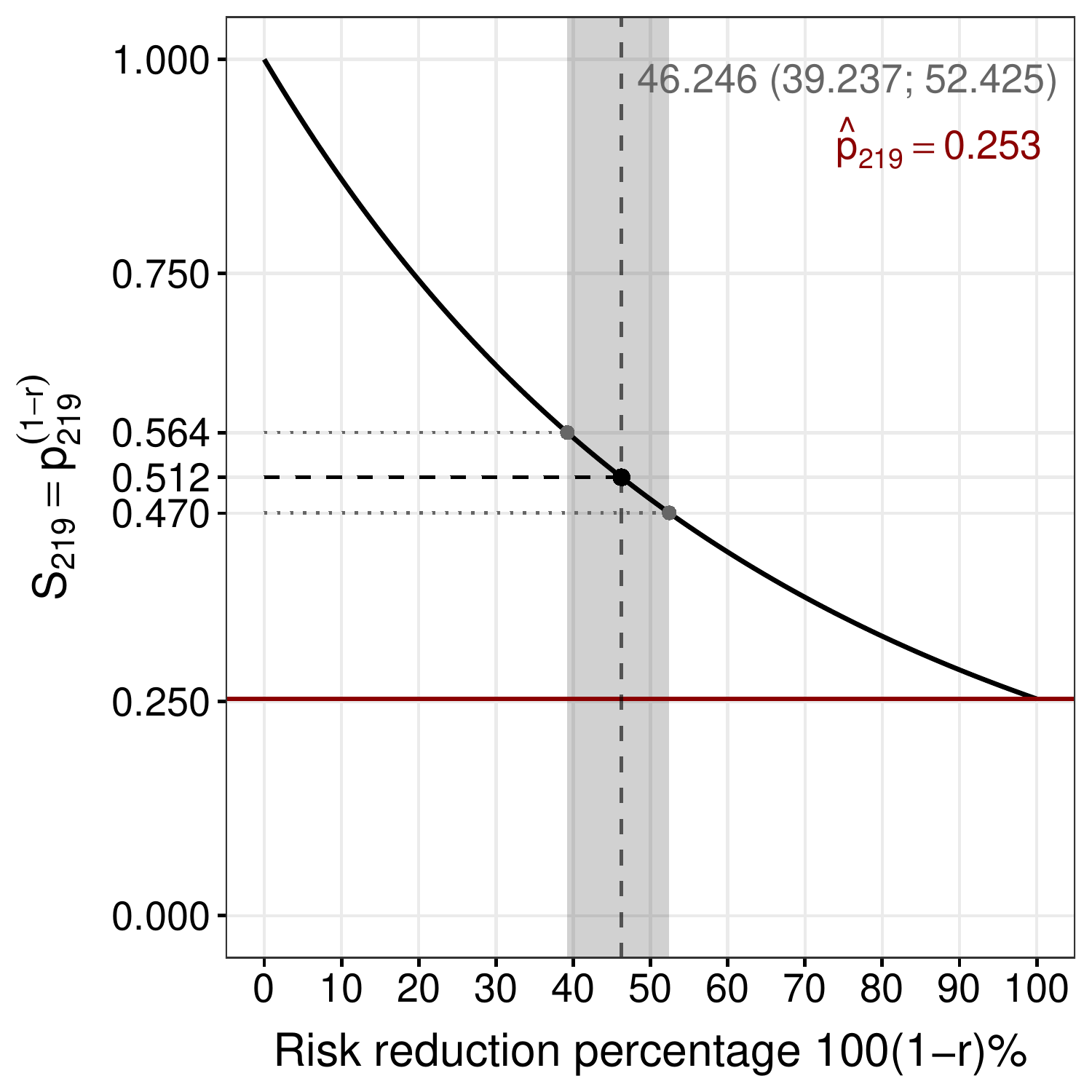}
         \caption{Survival function over risk reduction for patient 219.}
         \label{fig:individual_noprior_surv_vs_risk_reduction}
     \end{subfigure}
     \begin{subfigure}[b]{0.45\textwidth}
         \centering
         \includegraphics[width=7.2cm]{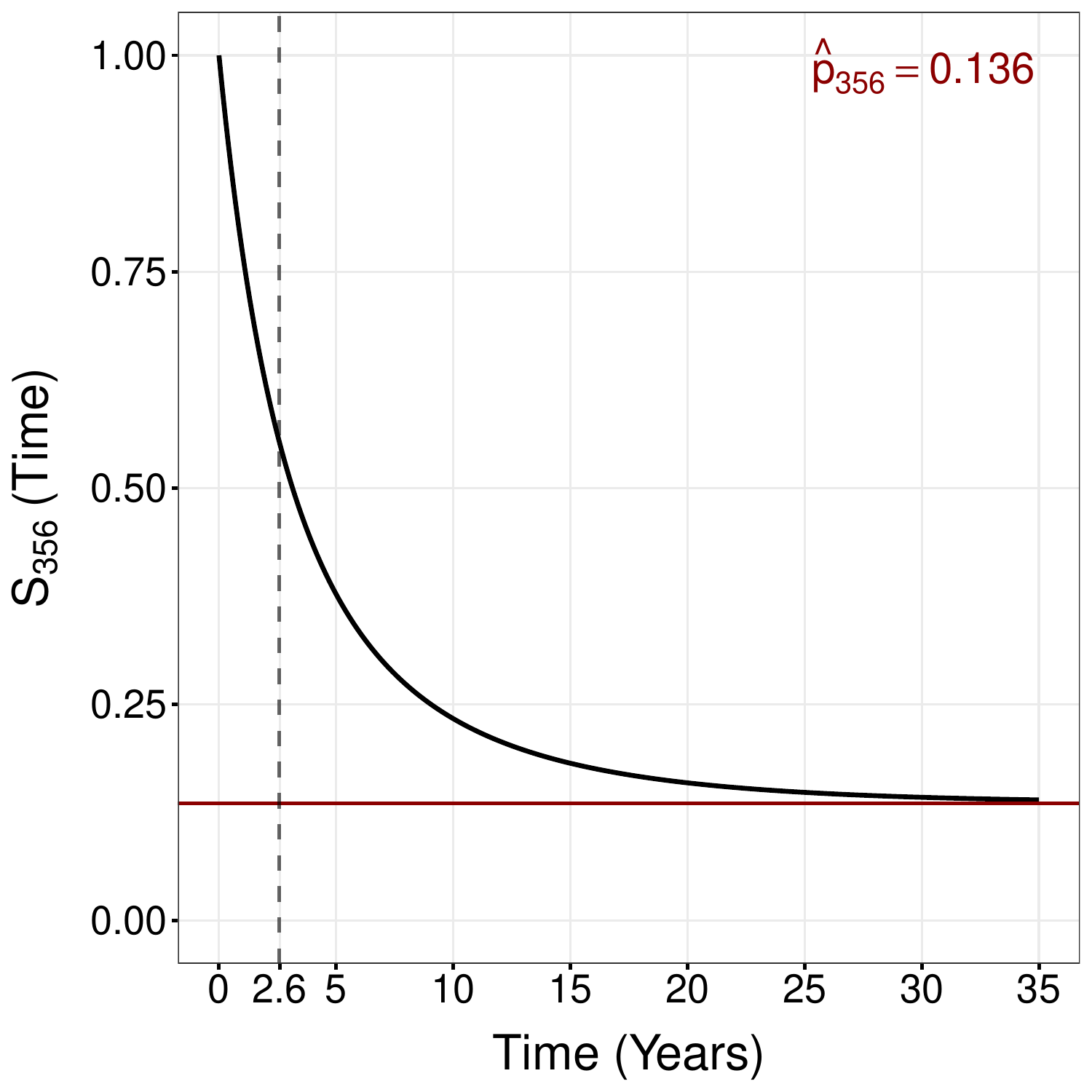}
         \caption{Survival function over time for patient 356.}
         \label{fig:individual_prior_surv_vs_time}
     \end{subfigure}
     \hspace{0.05cm} 
     \begin{subfigure}[b]{0.45\textwidth}
         \centering
         \includegraphics[width=7.2cm]{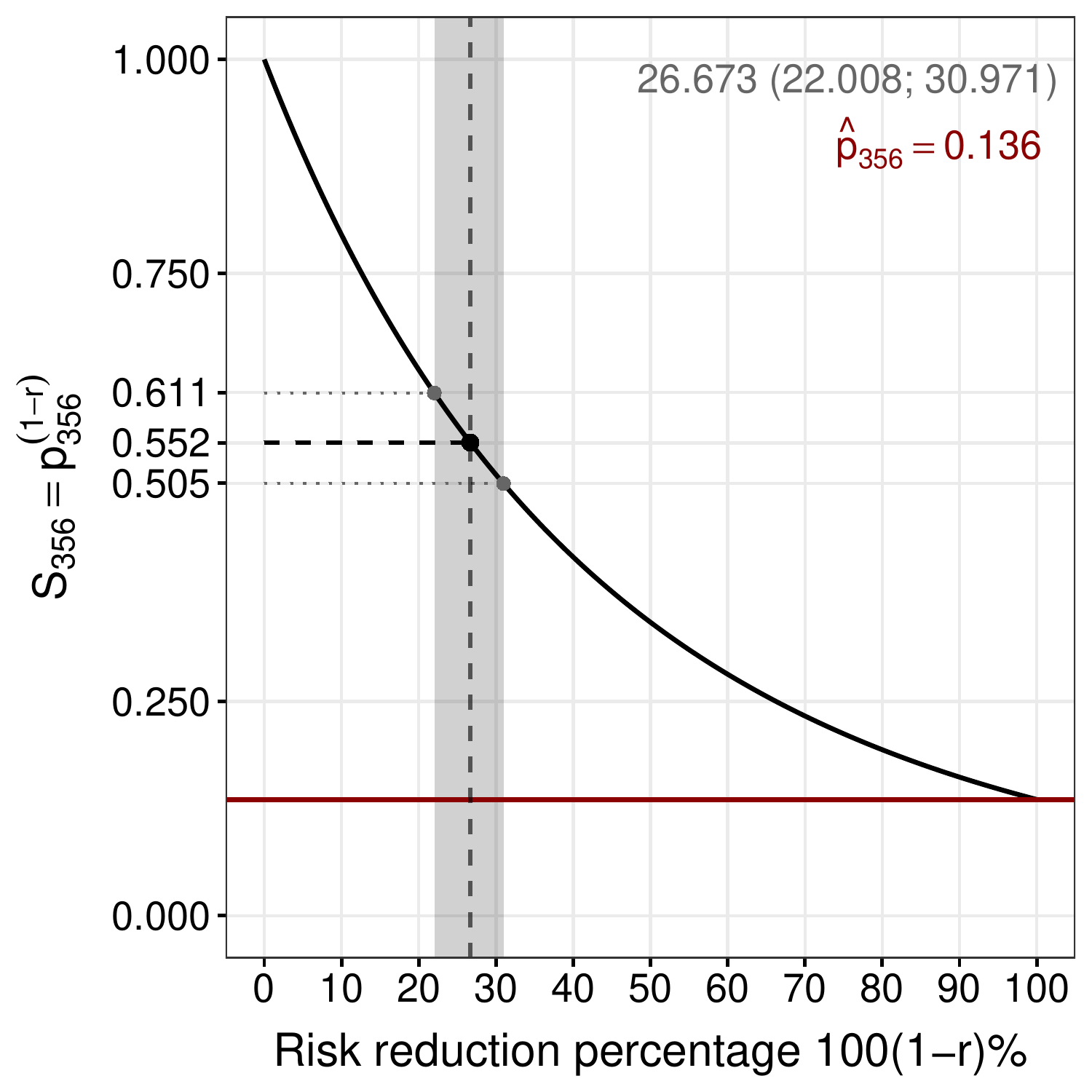}
         \caption{Survival function over risk reduction for patient 356.}
         \label{fig:individual_prior_surv_vs_risk_reduction}
     \end{subfigure}
     
     \caption{Estimated survival functions over time and risk reduction for distinct patient profiles under the defective joint model.}
     \label{fig:surv_individual}
\end{figure}

The results of Corollary \ref{cor1:survival_cure_risk_reduction} are illustrated in Figure \ref{fig:surv_individual} for two representative patient profiles (both corresponding to censored observations), providing a complementary joint analysis of survival and cure under the defective Gompertz distribution. In our analysis, patient 219 did not receive any treatment or medication before the experiment, whereas patient 356 received prior treatment. Figures \ref{fig:individual_noprior_surv_vs_time} and \ref{fig:individual_prior_surv_vs_time} present the conventional analysis of survival probability as a function of time $t$ (years). The survival curves were obtained by evaluating the defective Gompertz survival function for each posterior sample and subsequently averaging the resulting survival probabilities at each time point. Consequently, the displayed trajectories represent the posterior mean of the nonlinear survival function over time.

For the patient with the highest estimated cure probability (patient 219), the expected cure probability was $\hat{p}_{219}=0.253$. The corresponding survival curve approaches its plateau after approximately 30 years of follow-up. At the patient's censoring time ($t=5.1$ years), the estimated survival probability is approximately 50\%. In contrast, for patient 356, who had received treatment and medication prior to study entry, the expected cure probability is notably lower ($\hat{p}_{356}=0.136$). For this patient, the survival curve stabilizes after approximately 30 years of follow-up. Close to the last follow-up ($t=2.6$ years) the estimated survival probability is above 50\%.

Beyond the conventional time-based survival analysis, the proposed framework in this work also enables the assessment of survival as a function of the proportion of initial risk reduction, quantified by $1-r\in(0,1)$, as established in Corollary \ref{cor1:survival_cure_risk_reduction}. This parametrization eliminates the need to specify a particular follow-up time when evaluating the expected survival probability, since the analysis is instead conducted on the standardized unit interval representing the proportion of initial risk reduction and the probability of cure (time-independent). Exploiting the bijective relationship between the remaining risk quantity ($r$) and the corresponding global time ($t_r$), established in Equation \eqref{eq:global_time_and_risk_remaining}, the reduction in initial risk associated with each patient's observed survival time can be quantified. This quantity is illustrated by the grey regions in Figures \ref{fig:individual_noprior_surv_vs_risk_reduction} and \ref{fig:individual_prior_surv_vs_risk_reduction}. For patient 219, the observed censoring time corresponds to a posterior expected reduction in the initial risk of 46.246\%, with a 95\% credible interval ranging from 39.237\% to 52.425\%. Within this interval of risk reduction, the corresponding survival probability varies from approximately 0.470 to 0.564. In contrast, for patient 356, who received medication and treatment prior to study entry, the observed survival time corresponds to an initial risk reduction between 22.008\% and 30.971\% with 95\% posterior credibility, with an expected risk reduction at 26.673\%. Over this range, the associated survival probability varies from approximately 0.611 to 0.505, reflecting the greater uncertainty associated with the patient's prognosis. For both scenarios, the decrease over risk reduction reaches the plateau (asymptotic survival probability based on patients' profiles) at 100\% of risk reduction.

Although the survival curves exhibit distinct behaviors for the two patients, both are monotone non-increasing functions that converge asymptotically to their respective cure probabilities. This asymptotic behavior is observed regardless of whether survival is evaluated as a function of follow-up time or as a function of the percentage of initial risk reduction. The latter representation provides an interesting perspective for clinicians on individual survival by expressing the survival trajectory on a standardized risk-reduction scale rather than the conventional time scale.

\begin{figure}[h]
     \centering
     \begin{subfigure}[b]{0.45\textwidth}
         \centering
         \includegraphics[width=7.2cm]{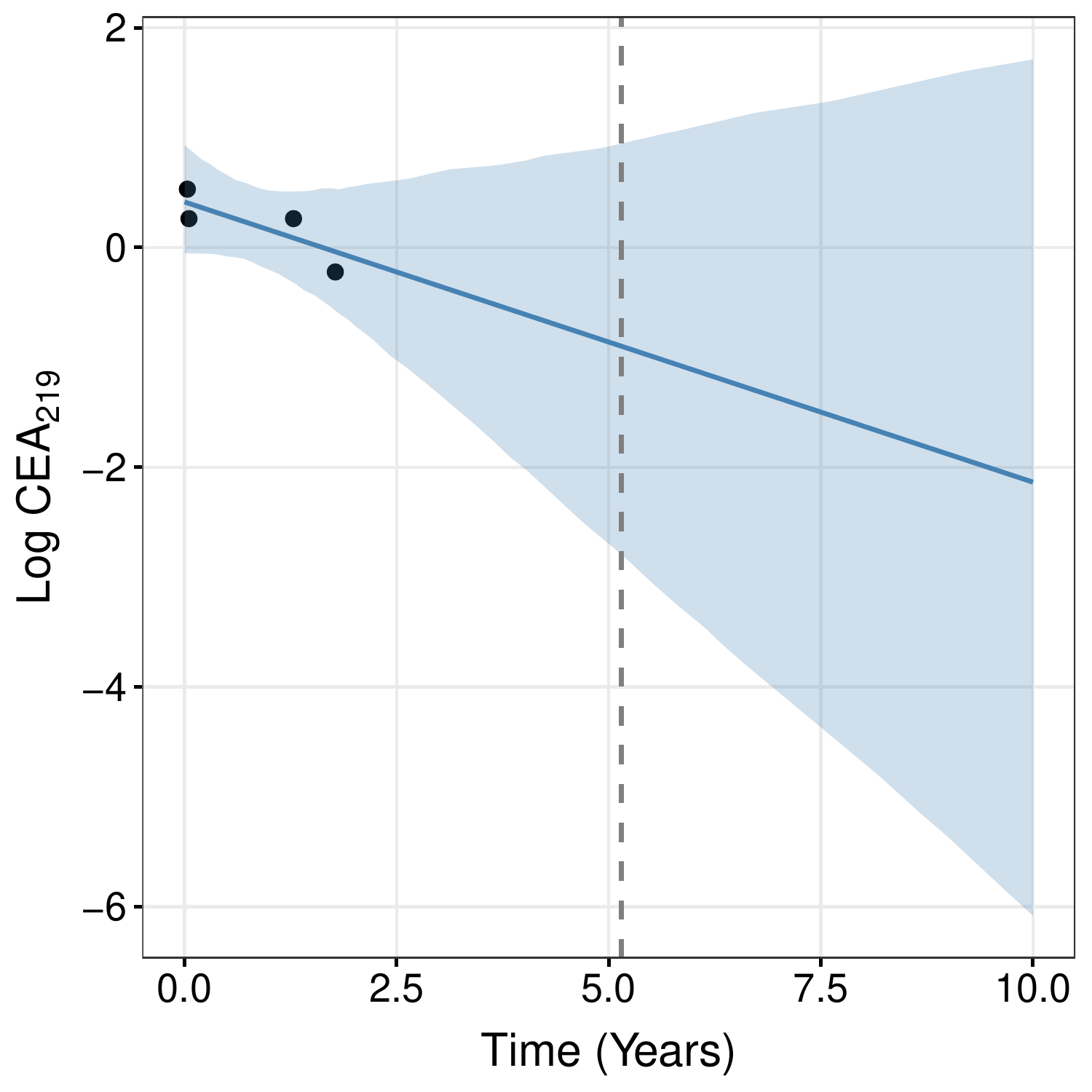}
         \caption{Logarithm of CEA over time for patient 219.}
         \label{fig:logcea_nopriormed}
     \end{subfigure}
     \hspace{0.05cm}
     \begin{subfigure}[b]{0.45\textwidth}
         \centering
         \includegraphics[width=7.2cm]{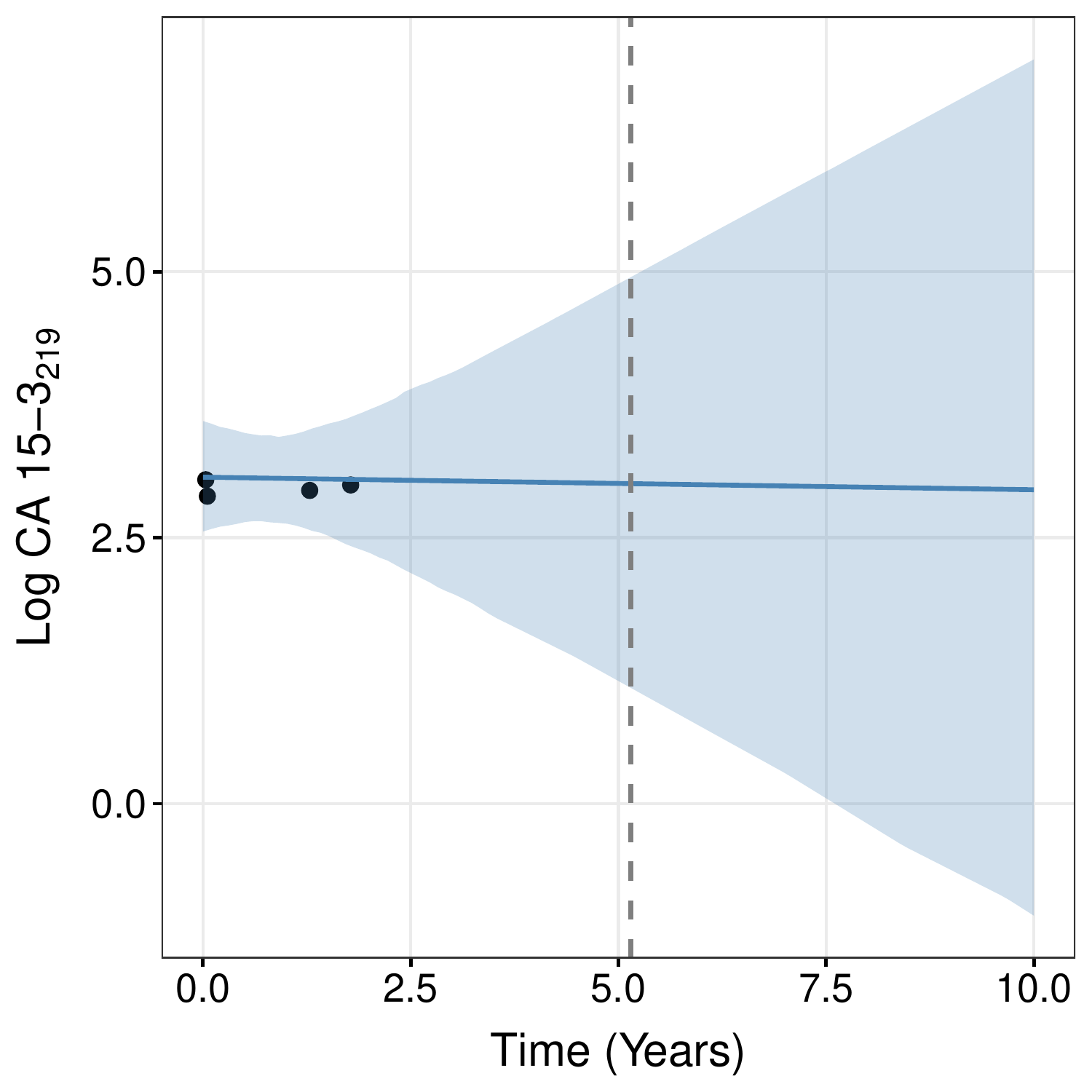}
         \caption{Logarithm of CA 15-3 over time for patient 219.}
         \label{fig:logca153_nopriormed}
     \end{subfigure}
     \begin{subfigure}[b]{0.45\textwidth}
         \centering
         \includegraphics[width=7.2cm]{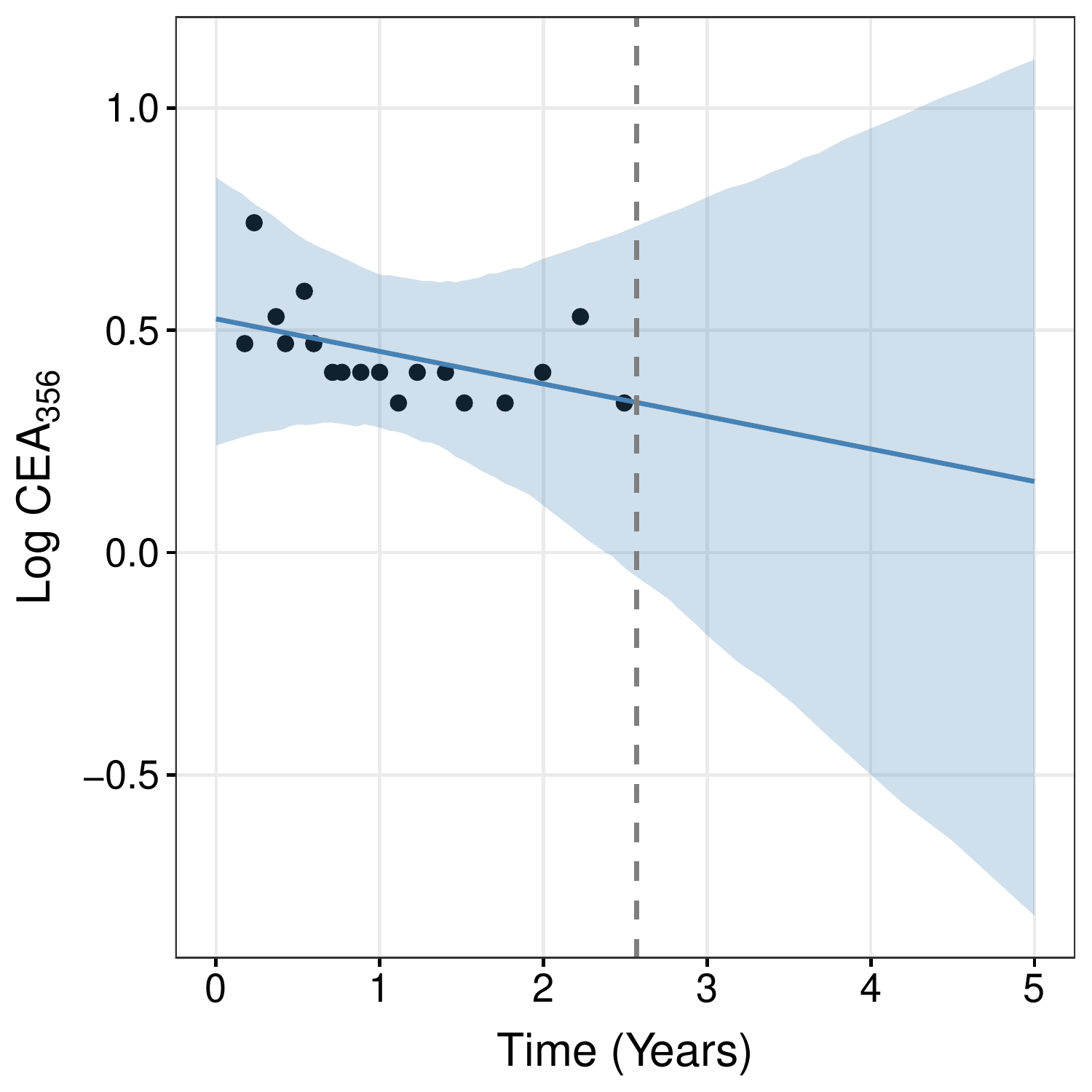}
         \caption{Logarithm of CEA over time for patient 356.}
         \label{fig:logcea_priormed}
     \end{subfigure}
     \hspace{0.05cm} 
     \begin{subfigure}[b]{0.45\textwidth}
         \centering
         \includegraphics[width=7.2cm]{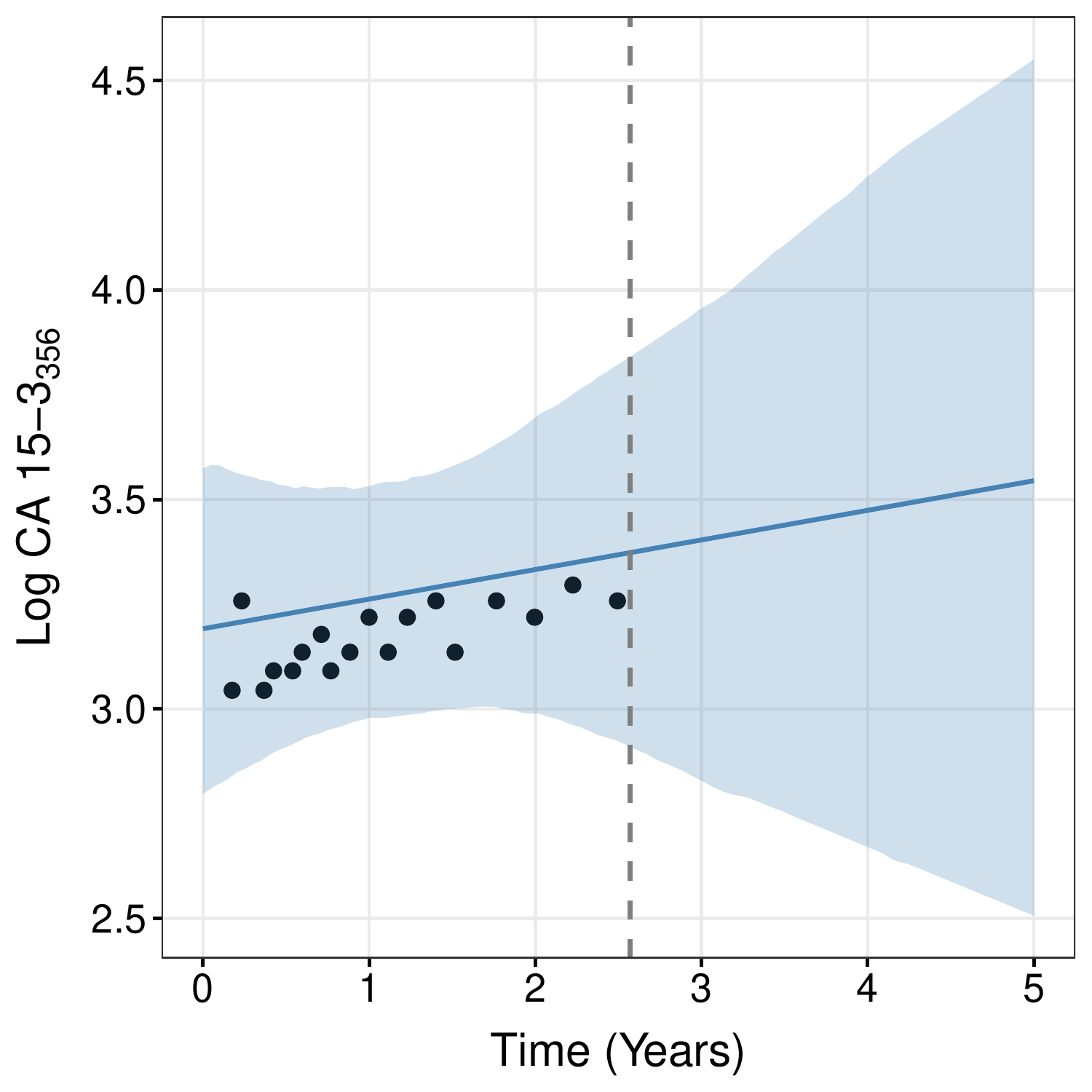}
         \caption{Logarithm of CA 15-3 over time for patient 356.}
         \label{fig:logca153_priormed}
     \end{subfigure}
     
     \caption{Observed log-transformed CEA and CA 15-3 biomarker values and estimated longitudinal trajectories with 95\% credible intervals for censored patients 305 (no prior medications) and 620 (prior medications).}
     \label{fig:longitudinal_profiles}
\end{figure}

Figure \ref{fig:longitudinal_profiles} presents the estimated longitudinal profiles of the biomarkers $\log \text{CEA}$ and $\log \text{CA 15-3}$ for patients 219 and 356. The dashed vertical line in each panel indicates the patient's failure time. The objective is to characterize the latent biomarker trajectories by smoothing measurement error and highlighting the underlying patient-specific evolution throughout the follow-up period, while also providing understanding of the longitudinal pattern for a short time horizon beyond the observed follow-up. The estimated longitudinal trajectories of $\log \text{CEA}$ differ substantially between the two patients. Patient 219, who did not receive any treatment or medication prior to study entry, exhibits a relatively stable biomarker trajectory throughout the follow-up period. In contrast, patient 356, who had received treatment or medication before entering the study, displays greater variability in the trajectory of $\log \text{CEA}$ during the first year of follow-up. For the biomarker $\log \text{CA 15\text{-}3}$, patient 219 exhibits a stable longitudinal profile, resulting no increase in the linear trajectory that extends beyond the observed follow-up period. Similarly, patient 620 also presents a relatively stable trajectory, with only minor fluctuations over time.

\newpage

\section{Conclusions}
\label{sec:conclusions}
In this work, we proposed an extension of the defective Gompertz model for the joint modeling of longitudinal and survival data by incorporating a frailty structure presented by \cite{alvesneto2025new}. This extension accounts for unobserved heterogeneity among individuals and provides a more integrated approach to the analysis of joint longitudinal and cure-survival outcomes. In addition, we established two theoretical results and a corollary that deepen the interpretation of the defective Gompertz distribution and its implications for survival analysis.

The first theorem characterizes the individual cure probability, whereas the second introduces a novel result for quantifying individual risk reduction over clinical follow-up time. In particular, under a parsimonious parametric formulation of defective modeling, the proposed result makes it possible to investigate the time required for an individual's risk to decrease by a prespecified proportion, accounting for covariates, random effects, and frailty. The accompanying corollary further characterizes the relationship between the defective property of the distribution, the cure probability, and risk reduction, providing additional insights into the interpretation of survival outcomes.

A simulation study was conducted to evaluate the performance of the proposed framework. The first part investigated the frequentist properties of the Bayesian parameter estimates under a low-information prior specification. The results indicated improved estimation performance as the sample size increased. In particular, the average bias of the survival submodel parameter estimates were close to zero for sample sizes of at least 500 individuals. More importantly, the coverage probability was substantially affected when the frailty term was omitted under a data generating process considering heterogeneity among individuals. In contrast, incorporating frailty yielded coverage probabilities close to the nominal level, even with a sample size of 300 individuals. These findings highlight the importance of accounting for unobserved heterogeneity when conducting Bayesian inference in joint models with a cure fraction. The second part of the simulation study assessed the bias of the proposed risk reduction measure. Except for the scenario with a sample size of 100 individuals, the bias tended to concentrate around zero across the clinical follow-up times considered in the simulation scenarios with a considerable low variability. These findings provide evidence of the potential of the proposed measure to quantify changes in individual risk over time, while also indicating that its finite-sample performance should be further investigated under limited sample sizes.

The application to real-world data of patients diagnosed with TNBC breast cancer illuteated the usefulness of the proposed model for identifying the defective behavior of the survival submodel in the joint modeling. It also highlighted the importance of incorporating frailty, as omitting this component led to shrinkage of the regression coefficients toward zero. Furthermore, the proposed risk reduction measure provided a complementary perspective on the relationship between the median cure probability and the median reduction in individual risk across different clinical follow-up times. Together, these results illustrate for clinicians and specialists how the proposed framework can support the joint interpretation of longitudinal trajectories, survival outcomes, cure probabilities, and changes in individual risk.

Several extensions are worth of exploration. First, the proposed framework could be extended to survival settings involving a cure fraction and competing risks, as well as to multi-state models. Second, the risk reduction concept could be developed for other defective distributions, including the inverse Gaussian and Dagum distributions, and not exclusively in joint models, to assess its general applicability across different survival model specifications. Third, future research could consider alternative longitudinal data structures, including discrete and continuous outcomes, as well as more flexible longitudinal submodels based on nonlinear functions, splines, or other suitable functional forms. These extensions could broaden the applicability of the proposed methodology and provide further insight into the joint analysis of longitudinal and survival data in the presence of long-term survivors.

% \begin{figure}[h]
%     \centering
%     \includegraphics[width=0.5\linewidth]{images/km_curve_probs_est.pdf}
%     \caption{Non-parametric survival curve for breast cancer data with posterior mean and credible intervals estimated for global cure under the joint model applied for Breast cancer.}
%     \label{fig:km_curve_probs_est}
% \end{figure}

% \begin{figure}[H]
%      \centering
%      \begin{subfigure}[b]{0.33\textwidth}
%          \centering
%          \includegraphics[width=5.5cm]{images/individual_cures_nopm.pdf}
%          \caption{No prior treatments/medications group.}
%          \label{fig:g1_bio_cea}
%      \end{subfigure}
%      \hfill 
%      \begin{subfigure}[b]{0.33\textwidth}
%          \centering
%          \includegraphics[width=5.5cm]{images/individual_cures_pm.pdf}
%          \caption{Prior treatments/medications group.}
%          \label{fig:g2_bio_cea}
%      \end{subfigure}
%      \hfill 
%      \begin{subfigure}[b]{0.33\textwidth}
%          \centering
%          \includegraphics[width=5.5cm]{images/individual_cures_unk.pdf}
%          \caption{Unknown group.}
%          \label{fig:g2_bio_cea}
%      \end{subfigure}
%      \caption{Individual survival probabilities from the defective Gompertz joint model for patients in the primary stage of breast cancer.}
%      \label{fig:biomarkers_measurements_example}
% \end{figure}

\bibliographystyle{apalike}
\bibliography{references}

% \section{Data and Code Availability}

% The R code used to implement the proposed defective Gompertz joint model with frailty, conduct the Monte Carlo simulation studies, and perform the real-data application is available at the GitHub repository: \url{https://github.com/Dionisioneto/Code-for-papers/tree/main/jointmodel_dgompertz_frailty}.

\newpage
\appendix

\section{Estimation of individual cure fractions with 95\% credible intervals}
\label{appx1}

\begin{figure}[h]
     \centering
     \begin{subfigure}[b]{0.4\textwidth}
         \centering
         \includegraphics[width=7.5cm]{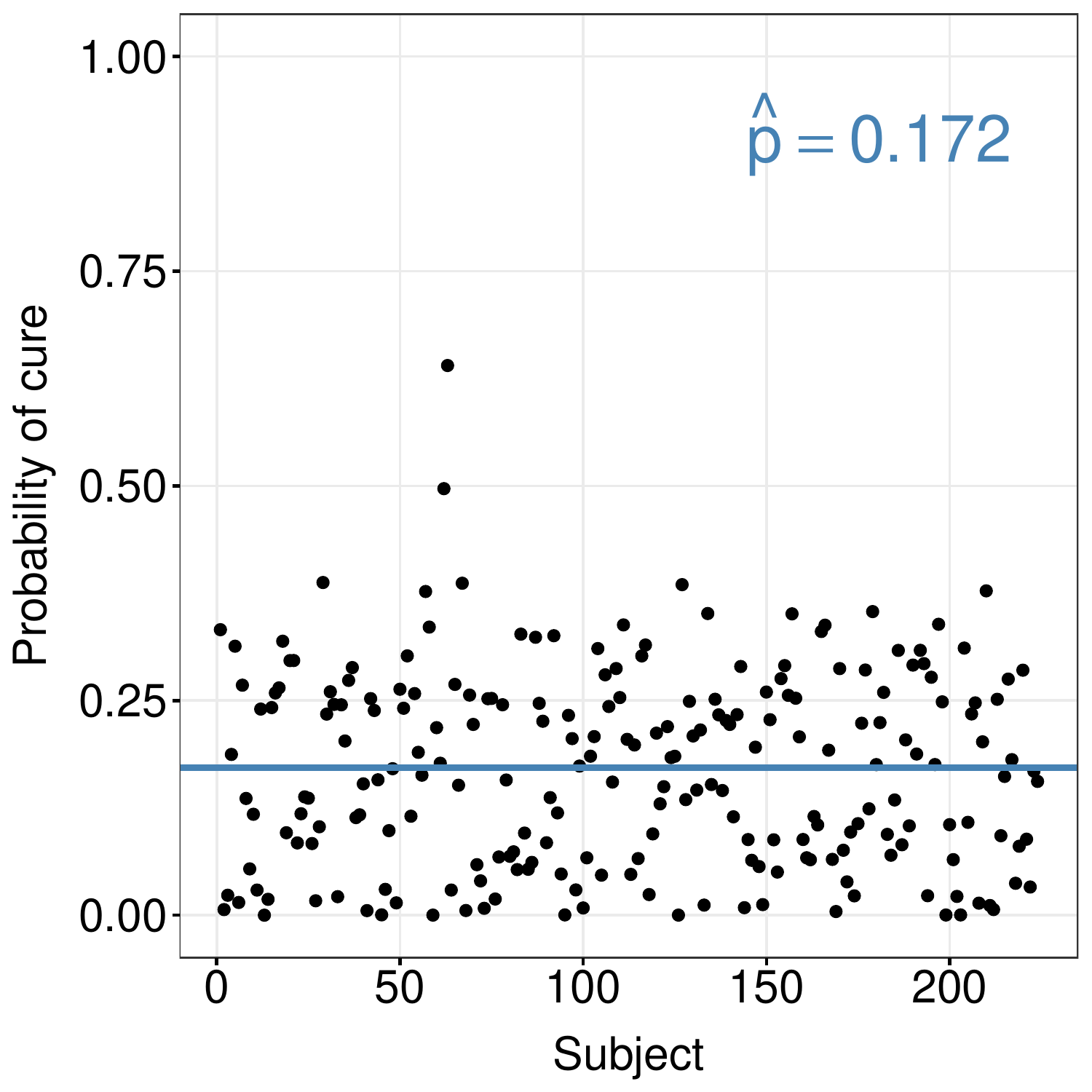}
         \caption{No prior treatments/medications group.}
         \label{fig:individual_cures_nopm}
     \end{subfigure}
     \hfill 
     \begin{subfigure}[b]{0.4\textwidth}
         \centering
         \includegraphics[width=7.5cm]{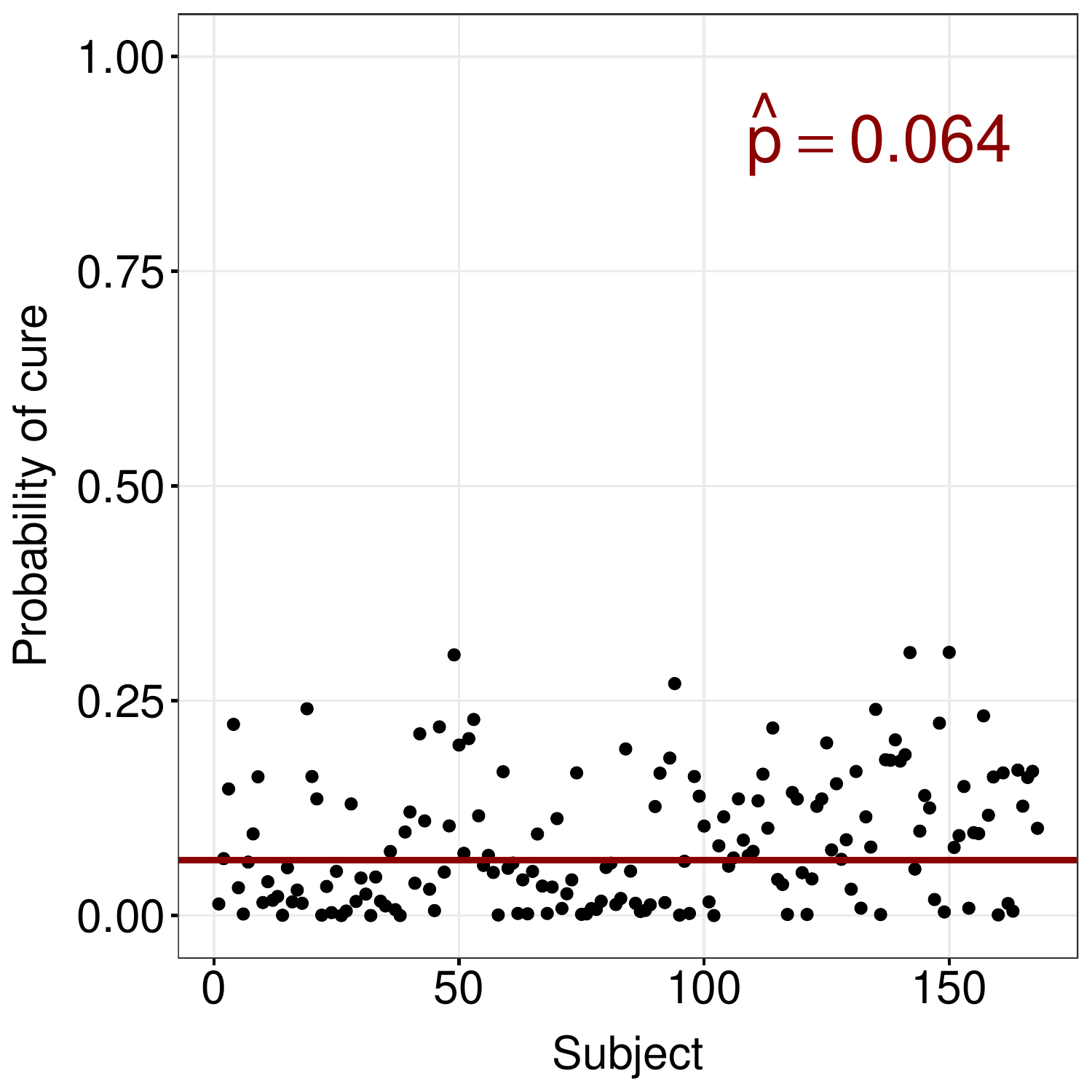}
         \caption{Prior treatments/medications group.}
         \label{fig:individual_cures_pma}
     \end{subfigure}
     \hfill 
     \begin{subfigure}[b]{0.4\textwidth}
         \centering
         \includegraphics[width=7.5cm]{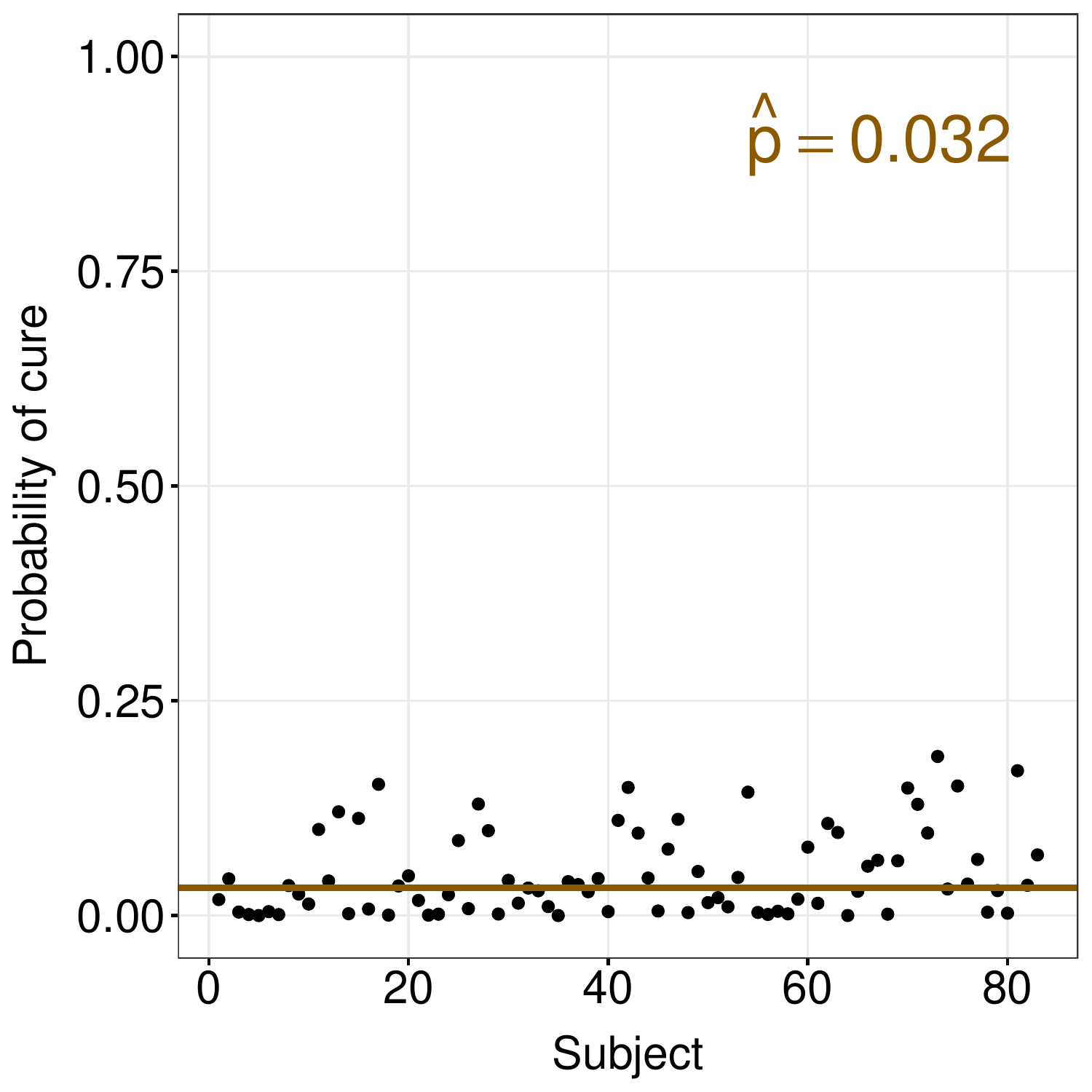}
         \caption{Unknown group.}
         \label{fig:individual_cures_unk}
     \end{subfigure}
     \caption{Expected individual survival probabilities from the defective Gompertz joint model for patients with TNBC.}
     \label{fig:cures_ind_probabilites_group}
\end{figure}

\newpage
\section{Defective joint modeling ignoring the frailty effect}
\label{appx1a}

\begin{table}[h]
\centering
\caption{Inferential summary of the defective joint model applied to breast cancer data without frailty.}
\begin{tabular}{lccc}
\toprule
\textbf{Parameter} & \textbf{Mean} & \textbf{SD} & \textbf{95\% CI} \\
\midrule
\multicolumn{4}{l}{\textbf{Survival}} \\ \hline

\quad $\mathbf{\alpha}$ & \textbf{-0.163} & \textbf{0.050} & \textbf{(-0.263, -0.064)} \\
\quad $\gamma_{0}$ & -1.116 & 0.104 & (-1.320, -0.913) \\
\quad $\psi_{\text{PM (Prior)}}$ & 0.278 & 0.142 & (-0.001, 0.558) \\
\quad $\psi_{\text{PM (Unknown)}}$ & 0.553 & 0.155 & (0.248, 0.857) \\
\quad $\gamma_{01}$ & -0.002 & 0.057 & (-0.114, 0.110) \\
\quad $\gamma_{11}$ & 0.192 & 0.177 & (-0.157, 0.542) \\
\quad $\gamma_{02}$ & 0.349 & 0.073 & (0.206, 0.492) \\
\quad $\gamma_{12}$ & 0.521 & 0.175 & (0.177, 0.866) \\ \hline

\multicolumn{4}{l}{\textbf{$\log$ CEA}} \\ \hline

\quad $\beta_{01}$ & 1.462 & 0.119 & (1.229, 1.696) \\
\quad $\beta_{11}$ & 0.440 & 0.049 & (0.343, 0.536) \\
\quad $\beta_{2(\text{Age} \leq 65)}$ & -0.202 & 0.140 & (-0.477, 0.074) \\
\quad $\sigma_{\varepsilon_{1}}$ & 0.366 & 0.004 & (0.359, 0.373) \\ \hline

\multicolumn{4}{l}{\textbf{$\log$ CA 15-3}} \\ \hline

\quad $\beta_{02}$ & 3.403 & 0.099 & (3.209, 3.598) \\
\quad $\beta_{12}$ & 0.389 & 0.051 & (0.289, 0.489) \\
\quad $\beta_{2(\text{Age} \leq 65)}$ & -0.102 & 0.114 & (-0.325, 0.121) \\
\quad $\sigma_{\varepsilon_{2}}$ & 0.375 & 0.004 & (0.368, 0.383) \\ \hline

\multicolumn{4}{l}{\textbf{Random effects ($\bm{\Sigma}$)}} \\ \hline

\quad $\sigma_{b01}$ & 1.364 & 0.047 & (1.279, 1.457) \\
\quad $\sigma_{b11}$ & 0.853 & 0.049 & (0.762, 0.955) \\
\quad $\sigma_{b02}$ & 1.183 & 0.042 & (1.104, 1.269) \\
\quad $\sigma_{b12}$ & 0.885 & 0.050 & (0.792, 0.986) \\
\quad $\rho_{(b_{01}, b_{11})}$ & 0.128 & 0.064 & (0.001, 0.253) \\
\quad $\rho_{(b_{01}, b_{02})}$ & 0.576 & 0.033 & (0.508, 0.638) \\
\quad $\rho_{(b_{01}, b_{12})}$ & 0.002 & 0.066 & (-0.123, 0.132) \\
\quad $\rho_{(b_{11}, b_{02})}$ & 0.101 & 0.069 & (-0.035, 0.235) \\
\quad $\rho_{(b_{11}, b_{12})}$ & 0.775 & 0.035 & (0.698, 0.837) \\
\quad $\rho_{(b_{02}, b_{12})}$ & -0.119 & 0.070 & (-0.250, 0.021) \\
\bottomrule
\end{tabular}
\label{tab:joint_model_nofrailty}
\end{table}

\newpage

\section{Approximation of marginals via INLA}
\label{appx2}

We proceed with a brief explanation of how the INLA handles the approximation task into three steps:

\begin{enumerate}
    \item Approximate the marginal posterior density distribution of the hyperparameters using the Laplace approximation:
    \begin{equation}
        \label{eq:marg_hyper_approx}
        \pi(\boldsymbol{\varphi} \mid \boldsymbol{D}) = \frac{\pi(\boldsymbol{\mathcal{X}}, \boldsymbol{\varphi} \mid \boldsymbol{D})}{\pi(\boldsymbol{\mathcal{X}} \mid \boldsymbol{\varphi}, \boldsymbol{D})} \approx \left. \frac{\pi(\boldsymbol{\varphi})\pi(\boldsymbol{\mathcal{X}} \mid \boldsymbol{\varphi})\pi( \boldsymbol{D} \mid \boldsymbol{\mathcal{X}}, \boldsymbol{\varphi})}{\pi_{G}(\boldsymbol{\mathcal{X}} \mid \boldsymbol{\varphi}, \boldsymbol{D})} \right|_{\boldsymbol{\mathcal{X}}=\boldsymbol{\mathcal{X}}^*(\boldsymbol{\varphi})}.
    \end{equation}
    In the above step, we first compute the mode and the Hessian at the mode of the proposed approximation $\tilde{\pi}(\boldsymbol{\varphi} \mid \boldsymbol{D})$, then the Gaussian  approximation $\pi_{G}(\boldsymbol{\mathcal{X}} \mid \boldsymbol{\varphi}, \boldsymbol{D})$ for $\pi(\boldsymbol{\mathcal{X}} \mid \boldsymbol{\varphi}, \boldsymbol{D})$ is obtained via a second order expansion of the likelihood around the mode of $\pi(\boldsymbol{\mathcal{X}} \mid \boldsymbol{\varphi}, \boldsymbol{D})$, $\boldsymbol{\mathcal{X}}^*(\boldsymbol{\varphi})$ as follows 

    \begin{align*}
        \log (\pi (\boldsymbol{\mathcal{X}} \mid \boldsymbol{\varphi}, \bm{D})) &\propto -\frac{1}{2} \boldsymbol{\mathcal{X}}^\top \boldsymbol{Q}(\boldsymbol{\varphi})\boldsymbol{\mathcal{X}} + \sum_{i=1}^{n} \left( l_{1i} (\boldsymbol{A}\boldsymbol{\mathcal{X}})_i - \frac{1}{2} l_{2i} (\boldsymbol{A}\boldsymbol{\mathcal{X}})_i^2 \right) \\
        &= -\frac{1}{2} \boldsymbol{\mathcal{X}}^\top \left(\boldsymbol{Q}(\boldsymbol{\varphi}) + \boldsymbol{A}^\top \boldsymbol{Z} \boldsymbol{A}\right) \boldsymbol{\mathcal{X}} - \boldsymbol{b}^\top \boldsymbol{A}\boldsymbol{\mathcal{X}}
    \end{align*}
    
    where $\boldsymbol{l_{1}}$ is an $n$-dimensional vector with entries $\{l_{1i}\}$ and $\boldsymbol{Z}$ is a diagonal matrix with $n$ entries $\{l_{2i}\}$. Note that both $\boldsymbol{b}$ and $\boldsymbol{D}$ depend on $\bm{\varphi}$, so the Gaussian approximation is for a fixed $\boldsymbol{\theta}$. The process is iterated to find $\boldsymbol{b}$ and $\boldsymbol{D}$ that gives the Gaussian approximation at the mode, $\boldsymbol{\mathcal{X}}^*(\boldsymbol{\varphi})$, so that
    
    % the goal is to propose an approximation to the denominator based on the mode $\boldsymbol{\mathcal{X}}^*(\boldsymbol{\varphi})$ of the latent field for a given configuration of $\boldsymbol{\varphi}$ using the Laplace approximation.

    \begin{equation}
    \boldsymbol{\mathcal{X}} \mid \boldsymbol{\varphi}, \bm{D} \sim \mathcal{N}(\boldsymbol{\mathcal{X}}^*(\boldsymbol{\varphi}) , \boldsymbol{Q}_{\mathcal{X}}^{-1}(\boldsymbol{\varphi})),
    \end{equation}
    
    where $\boldsymbol{Q}_{\mathcal{X}}(\boldsymbol{\varphi}) = \boldsymbol{Q}(\boldsymbol{\varphi}) + \boldsymbol{A}^\top \boldsymbol{Z}\boldsymbol{A}$. In this formulation, the graph of the Gaussian approximation consists of two components,
    
    \begin{enumerate}
        \item $\mathcal{G}_p$: the graph obtained from the prior of the latent field through $\boldsymbol{Q}(\boldsymbol{\varphi})$
        \item $\mathcal{G}_d$: the graph obtained from the data based on the non-zero entries of $\boldsymbol{A}^\top \boldsymbol{A}$
    \end{enumerate}

    \item Approximate the conditional posterior distribution of the latent field computed  form the joint Gaussian approximation in \eqref{eq:marg_hyper_approx}, i.e,

    \begin{equation}
    \label{eq:approx_latentfield1}
        \mathcal{X}_{j} \mid \bm{\varphi}, \bm{D} \sim \mathcal{N}((\mathcal{X}^{*}(\boldsymbol{\varphi}))_{j}, \left(Q^{-1}_{\mathcal{X}}(\bm{\varphi}\right))_{jj}).
    \end{equation}
    % There are three options to conduct this approximation: (a) using a Gaussian approximation (Rue et al., 2009), (b) propose again a Laplace approximation (Rue et al., 2009) or (c) by expanding the numerator and denominator up to a third order Taylor expansion and then apply the Laplace approximation.

    \item Approximate the marginal posterior distributions of the latent field using numerical integration,
    \begin{equation}
    \label{eq:approx_latentfield2}
        \pi(\mathcal{X}_j \mid \boldsymbol{D}) \approx \sum_{h=1}^{H} \pi_{G}(\mathcal{X}_j \mid \boldsymbol{\varphi}^*_h, \boldsymbol{D}) \tilde{\pi}(\bm{\varphi}_{h} \mid \boldsymbol{D}) \Delta_{h},
    \end{equation}
    from steps 1 and 2. The integration points $\{\boldsymbol{\varphi}_1, \dots, \boldsymbol{\varphi}_H\}$ are selected through a rotation using polar coordinates, taking into account the density distribution of these points. The quantity $\Delta h$ are the corresponding weights. Even though we propose a Gaussian for the conditional marginal posterior of $\mathcal{X}_{j}$ in \eqref{eq:approx_latentfield1}, the marginal posterior of $\mathcal{X}_{j}$ will be skewed due to the integration presented in \eqref{eq:approx_latentfield2}.
\end{enumerate}

The explanation above is the modern formulation of INLA, where the main difference consists of not taking into account the linear predictors $\bm{\eta}$ in the latent field $\bm{\mathcal{X}}$ as for the original formulation. The reader can find more details in \cite{van2023new}. This new methodology is implemented in the \texttt{R-INLA} package \citep{RueMartinoChopin2009} and \texttt{INLAjoint} package \citep{rustand2024fast} used in this work.

\section{Penalized complexity priors}
\label{appx3}

According to the methodology presented in Sections \ref{sec:simulation} and \ref{sec:application}, we will consider the univariate definition of PC priors proposed by \cite{Simpson2017}. The construction of PC priors is based on the definition of a base model, considered to be the simplest version, and the penalization of the complexity of more flexible models relative to this base model. This penalization is constructed using a distance measure based on the Kullback--Leibler divergence, which quantifies the deviation of the flexible model from the base model. The distance is then transformed into a complexity scale over an exponential distribution, resulting in a penalization that favors models close to the base model.

In the univariate scenario, the rate of the exponential distribution is determined by a tail probability specified by the user, allowing for the incorporation of knowledge about values deemed sufficiently large for the parameter of interest. Nonetheless, the hyperparameter of the PC prior controls the concentration of the prior around the base model and, consequently, the degree of penalization assigned to more complex models.

An important property discussed by \cite{Simpson2017} is its invariance to appropriate transformations of the complexity measure, which contributes to obtaining consistent priors under different model parameterizations. This property, however, must be distinguished from the reparameterization invariance associated with Jeffreys priors. While the Jeffreys prior is constructed from Fisher information and possesses general invariance to one-to-one parameter transformations, PC priors are constructed based on the distance between models and the choice of a base model, making the notion of complexity the central element of the construction.

Four principles lead the formulation of PC priors:

\begin{enumerate}
    \item \textbf{Occam's razor}: Following the principle of parsimony, a simpler model is preferable to a more complex alternative. In this context, the PC prior is designed to penalize deviations from a base model. In the formulation of Latent Gaussian Models (LGMs), hierarchical structures that include random effects, spatial dependence, or temporal autocorrelation introduce flexibility, which simultaneously increases model's complexity. Under the PC prior framework, a flexible model should only be preferred if the data provide sufficient evidence for it; otherwise, the model should naturally reduces towards its simpler base form. Instead of arbitrarily assigning a prior distribution to a parameter, the PC prior controls the structural distance between the complex model and the base model, utilizing its density function to penalize this distance. 
    %% $\xi$.
    \item \textbf{Measure of complexity}:  The Kullback-Leibler Divergence (KLD) is utilized to quantify this complexity, given by

    \begin{equation}
        \text{KLD}(f \mid\mid g) = \int_{\mathcal{X}} f(x; \xi) \, \log \left( \dfrac{f(x; \xi)}{g(x)} \right) \, dx,
    \end{equation}

    em $g(x) = f(x; \xi = \xi_{0})$, with $\xi_{0}$ representing the specific parameter value that simplifies the model to its base form. The KLD measures the information lost when the base density $g$ is used to approximate the complex density $f$. Therefore, using  asymptotic considerations, it becomes clear that the natural way to use the KLD in to define the (unidirectional) distance between two models with densities $f$ and $g$ is $d( f \mid \mid g) = \sqrt{2 \text{KLD} ( f \mid \mid g)}$. 
    
    \item \textbf{Constant rate penalization}: A constant decay rate $r$ implies an exponential prior distribution on the distance scale

    \begin{equation}
        \dfrac{\pi_{W}(W + bZ)}{\pi_{W}(Z)} = r^{Z}, \quad W, Z \geq 0 
    \end{equation}

    where $\pi_{a}(d) = \lambda \exp(\lambda d)$ and $r = \exp(-\lambda)$. The penalization for an additional distance $b$ does not depend on the initial amount of distance $a$. The constant decay rate ensures that every additional portion of distance in the parameter space is penalized equally, regardless of the starting point. The PC prior in the original parameter space is derived using the Jacobian transformation of variables, 

    \begin{equation}
        \pi(\xi) = \pi_{W}(W(\xi)) \left|\dfrac{d_{W}(\xi)}{d \xi}\right|.
    \end{equation}

    \item \textbf{User-defined scaling}:  The parameter $\lambda$ of the exponential prior is calibrated by establishing an assumption regarding a tail probability event:

    \begin{equation}
        P(Q(\xi) > a_{\xi}) = b_{\xi}.
    \end{equation}

    where $Q(\xi)$ is an interpretable transformation of the flexibility parameter, $a_{\xi}$ is a sensible, user-defined upper bound acting as a threshold for the tail event, and $b_{\xi}$ is the probability weight assigned to this event. These two quantities explicitly dictate how informative the resulting PC prior will be.
\end{enumerate}

% Figure \ref{fig:examples_pc_prior} presents different formats for PC prior controlling the values of assuming a funcao identidade $Q(\xi) = \xi$ e valores de threshold ($a_{}$)

% \begin{figure}[h]
%     \centering
%     \includegraphics[width=1\linewidth]{images/examples_pc_prior.pdf}
%     \caption{Examples of PC priors considering different thresholds and tail probabilities.}
%     \label{fig:examples_pc_prior}
% \end{figure}

% \begin{figure}
%      \centering
%      \begin{subfigure}[b]{0.33\textwidth}
%          \centering
%          \includegraphics[width=5.5cm]{images/individual_cures_nopm.pdf}
%          \caption{No prior treatments/medications group.}
%          \label{fig:individual_cures_nopm}
%      \end{subfigure}
%      \hfill 
%      \begin{subfigure}[b]{0.33\textwidth}
%          \centering
%          \includegraphics[width=5.5cm]{images/individual_cures_pm.pdf}
%          \caption{Prior treatments/medications group.}
%          \label{fig:individual_cures_pma}
%      \end{subfigure}
%      \hfill 
%      \begin{subfigure}[b]{0.33\textwidth}
%          \centering
%          \includegraphics[width=5.5cm]{images/individual_cures_unk.pdf}
%          \caption{Unknown group.}
%          \label{fig:individual_cures_unk}
%      \end{subfigure}
%      \caption{Expected individual survival probabilities from the defective Gompertz joint model for patients in the primary stage of breast cancer.}
%      \label{fig:cures_ind_probabilites_group}
% \end{figure}

\end{document}